\documentclass[12pt]{article}
\usepackage[top=25truemm,bottom=25truemm,left=22truemm,right=22truemm]{geometry}

\usepackage{indentfirst}
\usepackage{graphicx}
\usepackage{float}
\usepackage{url}
\usepackage{siunitx}
\usepackage{array}
\usepackage{amsmath}
\usepackage{amssymb}
\usepackage{fancybox}
\usepackage{ascmac}
\usepackage{bm}
\usepackage{mathrsfs}
\usepackage{cancel}
\usepackage{physics}
\usepackage{color}
\usepackage{authblk}
\usepackage{appendix}
\usepackage{comment}
\usepackage{mhchem}
\usepackage{caption,latexsym,amsfonts,mathtools,here}
\usepackage{subcaption}
\usepackage{braket}
\usepackage{booktabs}
\usepackage{hyperref}
\usepackage{multirow}
\usepackage[dvipsnames]{xcolor}
\usepackage{CJKutf8}
\usepackage[
  backend=biber,
  sorting=none,
  style=numeric-comp,
  doi=false, url=true, eprint=true
]{biblatex}
\numberwithin{equation}{section}

\newcommand{\no}{\nonumber}
\newcommand{\h}{\hspace{1mm}}

\newcommand{\ds}{\displaystyle}

\newcommand{\pa}{\partial}

\begin{document}

\begin{titlepage}

\begin{flushright}
{YITP-26-196, KOBE-COSMO-26-04}
\end{flushright}

\vspace{50pt}
\begin{center}
    
{\Large \bf Non-Hermitian gravitons in inflation}

\vspace{1cm}

{Sugumi Kanno$^{1,2,3}\, ,$ Jiro Soda$^{4}\, ,$ Akira Taniguchi$^{1}$\\}

\vspace{0.5cm}
{
{\it {\small $^1$Department of Physics, Kyushu University, Fukuoka 819-0395, Japan} \\[2pt]
\it {\small $^2$ Quantum and Spacetime Research Institute, Kyushu University}\\[2pt]
\it {\small $^3$ Center for Gravitational Physics and Quantum Information, \\Yukawa Institute for Theoretical Physics, Kyoto University} \\[2pt]
\it {\small $^4$Department of Physics, Kobe University, Kobe 657-8501, Japan}}}
\vspace{2cm}

\end{center}

\begin{abstract}
Motivated by quantum gravity, we investigate the effects of non-Hermitian graviton evolution during inflation on primordial gravitational waves. We introduce a time-dependent imaginary contribution to the graviton frequency, common to all modes,
during a finite period of inflation. Using a time-dependent Dyson map, we obtain an equivalent Hermitian description of the system and calculate the tensor power spectrum. We analytically show that the enhancement mechanism considered here requires the imaginary part of the graviton frequency to change sign during inflation. Interestingly, we find numerically that a prominent
and narrow peak can appear in the tensor power spectrum on small scales while the spectrum on large scales remains close to the standard prediction. Depending on the duration of the non-Hermitian phase, the peak may lie within the frequency bands of
future space-based gravitational wave detectors.
\end{abstract}
\end{titlepage}

\setcounter{page}{2}
\setcounter{tocdepth}{1}
\tableofcontents
\section{Introduction}
\label{sec:intro}
One of the fundamental questions in quantum gravity is whether the conventional formulation of quantum mechanics remains valid. A well-known example is the question of whether unitarity is preserved in black hole evaporation~\cite{Hawking:1976ra}. In the context of inflation, modifications to the quantum dynamics of gravitons may leave observable imprints on primordial gravitational waves. To explore this possibility, we consider a non-Hermitian Hamiltonian for gravitons during inflation.

Non-Hermitian Hamiltonians naturally arise in the effective description of open quantum systems~\cite{Dalibard:1992zz}. For example, a non-Hermitian effective Hamiltonian can be obtained by eliminating degrees of freedom associated with external channels~\cite{Feshbach:1962projection}. Non-self-adjoint spectral problems also arise in the study of resonances and quasinormal modes due to outgoing or absorbing boundary conditions~\cite{Leung:1998biorthogonal}. In these examples, non-Hermiticity reflects the loss of probability from the system or subsystem under consideration.

In contrast to these examples, we consider a non-Hermitian formulation of quantum mechanics in which the physical norm is conserved. In this formulation, the generator of time evolution is non-Hermitian with respect to the usual inner product, and a positive metric operator is introduced to define the physical inner product. The metric operator is required to ensure unitary time evolution with respect to the physical inner product. Using an invertible time-dependent Dyson map, one can obtain an equivalent Hermitian description~\cite{Cius:2022fse,Fring:2015sjp}. The two descriptions yield the same physical predictions provided
that the states and observables are transformed
consistently~\cite{Mostafazadeh:2003Hermiticity}.
In the following, we work in the Hermitian representation to investigate how non-Hermiticity affects the tensor power spectrum generated during inflation.

One of the motivations for considering such a non-Hermitian
Hamiltonian comes from models incorporating a minimal length. If inflation lasted sufficiently long, the physical wavelengths of the modes observable today would have been shorter than the Planck length at the beginning of inflation. This is known as the trans-Planckian problem of inflation~\cite{Martin:2000xs}.
In this context, the effects of short-distance physics have been investigated by introducing modified dispersion
relations~\cite{Niemeyer:2001qe}. Another approach is to specify the initial vacuum state for each mode when its physical momentum reaches a prescribed value~\cite{Danielsson:2002kx}.
The effects of such initial conditions on the primordial scalar and tensor power spectra have also been
investigated~\cite{Easther:2002xe}.

Kempf investigated the effects of a minimal length on the dynamics of a scalar field in an expanding universe by introducing deformed canonical commutation relations~\cite{Kempf:2000ac}. Such a deformation of the commutation relations between position and momentum leads to a lower bound on the uncertainty in position~\cite{Kempf:1994su}. Bagchi and Fring studied a quantum oscillator with a similar deformation of the canonical commutation relation and showed that, in a particular representation, both the position operator and the Hamiltonian are non-Hermitian with respect to the usual inner product~\cite{Bagchi:2009wb}. Since tensor modes during inflation are described by quantum
oscillators, it is worthwhile to explore the effects of a
non-Hermitian contribution to the graviton Hamiltonian.

Another motivation comes from semiclassical quantum cosmology. In the case of tensor perturbations in de Sitter space, a Born--Oppenheimer expansion of the Wheeler--DeWitt equation gives rise to quantum gravitational corrections to the mode equations. In particular, the corrections to the squared frequency of each mode can have an imaginary part~\cite{Brizuela:2015tzl}. It has also been shown that unitary time evolution can be maintained
at the order considered in the expansion by appropriately defining the physical inner product~\cite{Chataignier:2020fap}.

Motivated by the above considerations, we introduce a time-dependent imaginary part into the graviton frequency during a finite period of inflation. For a mode with comoving wavenumber $k$, we take the frequency to be $\omega(\tau)=k+i\omega_{\rm I}(\tau)$, where $\tau$ denotes conformal time and $\omega_{\rm I}(\tau)$
is independent of $k$. In this paper, we adopt a phenomenological approach without specifying the microscopic origin of $\omega_{\rm I}(\tau)$. Starting from the Bunch--Davies vacuum~\cite{Bunch:1978yq}, we investigate the time evolution of gravitons in the equivalent Hermitian representation and calculate the tensor power spectrum at the end of inflation. In particular, we investigate how the sign and magnitude of the imaginary part, as well as the duration of the non-Hermitian evolution, affect the tensor power spectrum.
We derive conditions for the appearance of a prominent peak
in the tensor power spectrum. Interestingly, we find that the tensor power spectrum can be significantly enhanced on small scales while remaining close to the standard prediction on
large scales. These conditions will be useful for investigating whether microscopic models of quantum gravity can lead to such an enhancement of primordial gravitational waves.

The paper is organized as follows.
In Section~\ref{sec:review}, we briefly review the formalism of time-dependent non-Hermitian quantum mechanics. In Section~\ref{sec:graviton}, we introduce a non-Hermitian graviton Hamiltonian by allowing the mode frequency to have an imaginary part.
In Section~\ref{sec:result}, we develop a formalism for
calculating the tensor power spectrum.
In Section~\ref{sec:general-conditions}, we derive conditions on $\omega_{\rm I}(\tau)$ for the appearance of a prominent peak in the tensor power spectrum.
In Section~\ref{sec:smooth}, we consider several continuously differentiable profiles of the imaginary part of the frequency and numerically investigate how these profiles affect the position, height, and width of the peak. Section~\ref{sec:conclusion} is devoted to the conclusions.

\section{Time-dependent non-Hermitian quantum mechanics}
\label{sec:review}
In this section, we briefly review the formalism of time-dependent non-Hermitian quantum mechanics. We then introduce quadratic Hamiltonians and their matrix representation, which will be used to describe the dynamics of gravitons.
\subsection{Dyson maps and physical observables}
Let us first recall how the non-Hermitian and Hermitian
descriptions of a quantum system are related through a
time-dependent Dyson map~\cite{Cius:2022fse}. In this section, we use $t$ to denote time, while in
Sec.~\ref{sec:graviton} we use conformal time $\tau$.

Let $\ket{\Psi(t)}$ and $\ket{\psi(t)}$ be the state vectors in the non-Hermitian and Hermitian representations, respectively. Their time evolution is governed by a generally non-Hermitian operator $\hat H(t)$ and a Hermitian Hamiltonian $\hat h(t)$,
respectively. The Schr\"odinger equations are given by
	\begin{align}
	i\pa_t\ket{\Psi}&=\hat H\ket{\Psi}\, ,\h \hat H^{\dag}\ne \hat H\, ,\\[4pt]
	i\pa_t\ket{\psi}&=\hat h\ket{\psi}\, ,\h \hat h^{\dag}=\hat h\, .
	\label{eq:two-schrodinger}
	\end{align}
The two state vectors are related by an invertible time-dependent Dyson map $\hat\eta(t)$ as follows:
	\begin{align}
	\ket{\psi}&=\hat\eta\ket{\Psi}\, .
	\label{eq:general-dyson-state}
	\end{align}
Since the two state vectors represent the same physical state, once the initial state is specified in one representation, that in the other representation is determined by Eq.~\eqref{eq:general-dyson-state}.
Differentiating both sides of this equation with respect to
time and using the Schr\"odinger equations, we obtain
	\begin{align}
	\hat h&=\hat\eta\hat H\hat\eta^{-1}
	+i(\partial_t\hat\eta)\hat\eta^{-1}\, .
	\label{eq:dyson-hamiltonian}
	\end{align}
Note that the second term on the right-hand side arises from the time dependence of the Dyson map.
Since $\hat h$ is Hermitian, time evolution in the
non-Hermitian representation is unitary with respect to
the physical inner product defined below~\cite{Fring:2015sjp}.

Let us now introduce a positive metric operator defined by
	\begin{align}
	\hat\Theta
	&=\hat\eta^{\dag}\hat\eta\, .
	\label{eq:metric-definition}
	\end{align}
Assuming that the Dyson map is invertible on the domain under consideration, we define the physical inner product in the non-Hermitian representation as follows:
	\begin{align}
	\braket{\Psi_1|\Psi_2}_\Theta
	&=\bra{\Psi_1}\hat\Theta\ket{\Psi_2}
	=\braket{\psi_1|\psi_2}\, .
	\label{eq:metric-inner}
	\end{align}
For a normalized physical state, we have
$\braket{\psi|\psi}=\bra{\Psi}\hat\Theta\ket{\Psi}=1\, .$ Note that the norm with respect to the usual inner product,
$\braket{\Psi|\Psi}$, need not be unity and may vary with time.
Taking the Hermitian conjugate of Eq.~\eqref{eq:dyson-hamiltonian} and using
$\hat h^\dag=\hat h$ and $\hat\Theta=\hat\eta^\dag\hat\eta\, ,$
we obtain 	
    \begin{align}
	i\partial_t\hat\Theta
	=\hat H^\dagger\hat\Theta-\hat\Theta\hat H\, .
	\label{eq:metric-evolution}
	\end{align}
It follows from the Schr\"odinger equation and
Eq.~\eqref{eq:metric-evolution} that
	\begin{align}
	\partial_t\bra{\Psi}\hat\Theta\ket{\Psi}=0\, .
	\end{align}
Thus, the norm with respect to the physical inner product
is conserved.

Let $\hat U(t,t_i)$ be the evolution operator in the
non-Hermitian representation, such that
$\ket{\Psi(t)}=\hat U(t,t_i)\ket{\Psi(t_i)}\, .$
Since the physical norm is conserved for any initial state,
we have
	\begin{align}
	\hat U^\dagger(t,t_i)\hat\Theta(t)\hat U(t,t_i)
	=\hat\Theta(t_i)\, .
	\end{align}
Hence, the metric operator at time $t$ is determined by
its initial value as
	\begin{align}
	\hat\Theta(t)
	&=(\hat U^{-1})^{\dagger}
	\hat\Theta(t_i)\hat U^{-1}\, .
	\label{eq:general-metric-transport}
	\end{align}
Let us now consider physical observables.
For an observable $\hat A=\hat A^{\dag}$ in the
Hermitian representation, the corresponding operator
in the non-Hermitian representation is given by
	\begin{align}
	\hat O&=\hat\eta^{-1}\hat A\hat\eta\, .
	\label{eq:general-observable}
	\end{align}
Since $\hat O^{\dag}\hat\Theta=\hat\Theta\hat O\, ,$
the operator $\hat O$ is Hermitian with respect to
the physical inner product.
Using $\ket{\psi}=\hat\eta\ket{\Psi}$ and
$\hat\Theta=\hat\eta^{\dag}\hat\eta\, ,$ we obtain
	\begin{align}
	\bra{\Psi}\hat\Theta\hat O\ket{\Psi}
	&=\bra{\psi}\hat A\ket{\psi}\, .
	\label{eq:general-expectation}
	\end{align}
Thus, the expectation value of an observable is the same
in the two representations.
This equivalence also holds for expectation values of
products of operators at equal times.
In particular, we can calculate equal-time two-point
functions in the Hermitian representation. 

\subsection{Quadratic non-Hermitian Hamiltonians}
To describe quadratic Hamiltonians, it is convenient to
introduce the generators $\hat K_0$ and $\hat K_\pm$ of
the $SU(1,1)$ algebra, which satisfy the
following relations:
	\begin{align}
	[\hat K_0,\hat K_\pm]&=\pm\hat K_\pm\, ,\qquad
	[\hat K_+,\hat K_-]=-2\hat K_0\, ,\qquad
	\hat K_0^{\dagger}=\hat K_0\, ,\qquad
	\hat K_+^{\dagger}=\hat K_-\, .
	\label{eq:general-algebra}
	\end{align}
In terms of these generators, we write the quadratic
Hamiltonian as
	\begin{align}
	\hat H&=2\omega\hat K_0+2\alpha\hat K_-
	+2\beta\hat K_+\, .
	\label{eq:general-quadratic}
	\end{align}
Here, we allow $\omega$, $\alpha$, and $\beta$ to be
complex functions of time.
For the Hamiltonian to be Hermitian, $\omega$ must be
real and $\beta=\alpha^*\, .$

For the calculations in Sec.~\ref{sec:result}, it is
convenient to use the following $2\times2$ matrix
representation of the generators:
	\begin{align}
	K_0&=\frac12\begin{pmatrix}1&0\\0&-1\end{pmatrix}\, ,
	\quad
	K_+=\begin{pmatrix}0&1\\0&0\end{pmatrix}\, ,
	\quad
	K_-=\begin{pmatrix}0&0\\-1&0\end{pmatrix}\, .
	\label{eq:lie-matrices}
	\end{align}
Although these matrices satisfy the same commutation relations
as the operators, they do not satisfy the same relations
under Hermitian conjugation.
Indeed, we have $K_+^\dagger=-K_-$ for the matrices,
whereas $\hat K_+^\dagger=\hat K_-$ for the operators.
To reproduce the Hermitian conjugation relations of the
operators in the matrix representation, we introduce
the following operation for an arbitrary $2\times2$
matrix $Z$:
	\begin{align}
	Z^\sharp&=JZ^\dagger J\, ,\qquad
	J=\operatorname{diag}(1,-1)\, .
	\label{eq:sharp}
	\end{align}
Here, $Z^\dagger$ denotes the complex conjugate transpose
of $Z\, .$
One can easily verify that $K_0^\sharp=K_0$ and
$K_+^\sharp=K_-$, in agreement with the Hermitian
conjugation relations in Eq.~\eqref{eq:general-algebra}. Thus, Hermitian conjugation of the original operators
corresponds to the $\sharp$ operation in the matrix
representation.

\section{Non-Hermitian graviton Hamiltonian in inflation}
\label{sec:graviton}
Let us now apply the formalism developed in
Sec.~\ref{sec:review} to gravitons during inflation.
Starting from the action for tensor perturbations in de
Sitter space, we first derive the quadratic Hamiltonian.
We then introduce non-Hermiticity by allowing the graviton
frequency to have an imaginary part.

\subsection{Action and canonical variables}
Throughout this paper, we work in units where
$\hbar=c=1$ and denote the reduced Planck mass by
$M_{\rm Pl}\, .$
We consider tensor perturbations in a spatially flat
expanding universe, for which the line element is given by
	\begin{align}
	ds^2&=a^2(\tau)
	\bigl[-d\tau^2+(\delta_{ij}+h_{ij})dx^i dx^j\bigr]\, ,
	\label{eq:tensor-metric}
	\end{align}
where $a(\tau)$ is the scale factor, $\tau$ is conformal
time, and $\delta_{ij}$ denotes the Kronecker delta.
The tensor perturbation $h_{ij}$ satisfies the
transverse-traceless conditions
$\pa_i h_{ij}=\delta_{ij}h_{ij}=0\, .$
Hereafter, a prime denotes differentiation with respect
to conformal time, and we define the conformal Hubble
parameter by $\mathcal H=a'/a\, .$

We assume that the universe is described by an exact
de Sitter background during inflation.
Hence, the scale factor and the conformal Hubble parameter
are given by
	\begin{align}
	a(\tau)&=\frac{1}{H_{\rm inf}(2\tau_1-\tau)}\, ,\qquad
	\mathcal H(\tau)=\frac{1}{2\tau_1-\tau}\, ,\qquad
	\tau\leq\tau_1\, ,
	\label{eq:background}
	\end{align}
where $H_{\rm inf}=a'/a^2$ is the constant Hubble parameter during inflation and $\tau_1$ denotes the conformal time at the end of inflation. We adopt this convention for conformal time so that the scale factor can be smoothly connected to that
of the subsequent radiation-dominated era, in which
$a(\tau)\propto\tau$.

Let us expand the tensor perturbation in Fourier modes
as follows:
	\begin{align}
	h_{ij}(\tau,\bm x)
	&=\sum_{s=+,\times}\int\frac{d^3\bm{k}}{(2\pi)^{3/2}}\,
	h_{s,\bm k}(\tau)e_{ij}^{s}(\bm k)e^{i\bm k\cdot\bm x}\, .
	\label{eq:tensor-fourier}
	\end{align}
Here, $s=+,\times$ labels the two polarization modes,
and $e_{ij}^{s}(\bm k)$ denotes the corresponding
polarization tensor.
The polarization tensors satisfy the transverse-traceless
conditions and are normalized as
$e_{ij}^{s*}(\bm k)e_{ij}^{s'}(\bm k)=\delta_{ss'}\, .$
With the convention
$e_{ij}^{s}(-\bm k)=e_{ij}^{s*}(\bm k)\, ,$
the reality condition on $h_{ij}$ implies
$h_{s,-\bm k}=h_{s,\bm k}^*\, .$
Expanding the Einstein--Hilbert action up to quadratic
order in $h_{ij}$, we obtain
	\begin{align}
	S&=\frac{M_{\rm Pl}^2}{8}
	\int d\tau\,d^3\bm{x}\,a^2
	\left[h_{ij}'h_{ij}'-
	\pa_\ell h_{ij}\partial_\ell h_{ij}\right]
	\no\\[4pt]
	&=\frac{M_{\rm Pl}^2}{8}\sum_s
	\int d\tau\,d^3\bm{k}\,a^2
	\left[|h_{s,\bm k}'|^2-k^2|h_{s,\bm k}|^2\right]\, ,
	\label{eq:tensor-action}
	\end{align}
where $k=|\bm{k}|\, .$
Since the two polarization modes obey the same equations
of motion, we omit the polarization index $s$ in what follows.
Let us introduce the canonical variable
	\begin{align}
	v_{\bm k}&=\frac{aM_{\rm Pl}}{2}h_{\bm k}\, .
	\label{eq:canonical-field}
	\end{align}
Substituting this expression into Eq.~\eqref{eq:tensor-action},
we obtain the Lagrangian for each polarization:
	\begin{align}
	L=\frac12\int d^3\bm{k}\,\bigl[
	&v_{\bm k}'v_{-\bm k}'-k^2v_{\bm k}v_{-\bm k}
	-\mathcal{H}\left(v_{\bm k}'v_{-\bm k}
	+v_{\bm k}v_{-\bm k}'\right)
	+\mathcal{H}^2v_{\bm k}v_{-\bm k}
	\bigr]\, .
	\label{eq:canonical-action}
	\end{align}
Note that $v_{-\bm k}=v_{\bm k}^*\, ,$ and hence
the modes with wavevectors $\bm k$ and $-\bm k$
are not independent.
The integral is taken over all wavevectors with an
overall factor of $1/2$.
Here, we retain the mixed terms involving $v_{\bm k}$
and $v_{\bm k}'$ rather than eliminating them by
integration by parts, since this form
of the Lagrangian is convenient for the subsequent
Hamiltonian formulation.
The momentum conjugate to $v_{-\bm k}$ is then given by
	\begin{align}
	\pi_{\bm k}
	=\frac{\delta L}{\delta v_{-\bm k}'}
	=v_{\bm k}'-\mathcal{H}v_{\bm k}\, ,\qquad
	\pi_{-\bm k}=\pi_{\bm k}^*\, .
	\label{eq:canonical-momentum}
	\end{align}
Performing the Legendre transformation, we obtain
the Hamiltonian as follows:
	\begin{align}
	H&=\frac12\int d^3\bm{k}\,
	\left(\pi_{\bm k}v_{-\bm k}'
	+\pi_{-\bm k}v_{\bm k}'\right)-L
	\no\\[4pt]
	&=\frac12\int d^3\bm{k}\,
	\left[\pi_{\bm k}\pi_{-\bm k}
	+k^2v_{\bm k}v_{-\bm k}
	+\mathcal{H}\bigl(v_{\bm k}\pi_{-\bm k}
	+\pi_{\bm k}v_{-\bm k}\bigr)\right]\, .
	\label{eq:canonical-hamiltonian}
	\end{align}
\subsection{Quantization and the non-Hermitian Hamiltonian}
Let us now quantize the canonical variables by promoting
them to operators. For convenience, we discretize the comoving wavevectors by considering a finite comoving volume with periodic
boundary conditions. We introduce the annihilation and creation operators satisfying the canonical commutation relations
$[\hat a_{\bm k},\hat a_{\bm{k}'}^{\dagger}]
=\delta_{\bm k,\bm{k}'}$ and
$[\hat a_{\bm k},\hat a_{\bm{k}'}]=0\, .$
For each nonzero wavevector $\bm k$, the canonical operators are expressed as
	\begin{align}
	\hat v_{\bm k}
	&=\frac{\hat a_{\bm k}
	+\hat a_{-\bm k}^{\dagger}}{\sqrt{2k}}\, ,\qquad
	\hat\pi_{\bm k}
	=-i\sqrt{\frac{k}{2}}
	\left(\hat a_{\bm k}
	-\hat a_{-\bm k}^{\dagger}\right)\, .
	\label{eq:mode-oscillators}
	\end{align}
Substituting Eq.~\eqref{eq:mode-oscillators} into the canonical Hamiltonian~\eqref{eq:canonical-hamiltonian} and collecting the terms associated with a pair of modes with opposite momenta $(\bm k,-\bm k)$, we obtain
	\begin{align}
	\hat H_k
	&=k\left(\hat a_{\bm k}^{\dagger}\hat a_{\bm k}
	+\hat a_{-\bm k}^{\dagger}\hat a_{-\bm k}+1\right)
	+i\mathcal{H}
	\left(\hat a_{\bm k}^{\dagger}
	\hat a_{-\bm k}^{\dagger}
	-\hat a_{\bm k}\hat a_{-\bm k}\right)\, .
	\label{eq:pair-oscillator-hamiltonian}
	\end{align}
The terms proportional to $\mathcal{H}$ describe the creation and annihilation of graviton pairs with opposite momenta. To exploit the algebraic structure of the quadratic Hamiltonian, let us introduce the following generators:
	\begin{align}
	\hat K_0
	&=\frac{\hat N_{\bm k}+\hat N_{-\bm k}+1}{2}\, ,
	\qquad
	\hat K_+=\hat a_{\bm k}^{\dagger}
	\hat a_{-\bm k}^{\dagger}\, ,
	\qquad
	\hat K_-=\hat a_{\bm k}\hat a_{-\bm k}\, .
	\label{eq:generators}
	\end{align}
Here, $\hat N_{\bm k}
=\hat a_{\bm k}^{\dagger}\hat a_{\bm k}$ is the number operator for the mode with wavevector $\bm k\, .$ One can readily verify that these generators satisfy the $SU(1,1)$ algebra given in Eq.~\eqref{eq:general-algebra}. This algebraic structure enables us to use the $2\times2$ matrix representation introduced in the previous section. In terms of these generators, the Hamiltonian reads
	\begin{align}
	\hat H_k
	&=2k\hat K_0+2\alpha\hat K_-
	+2\alpha^*\hat K_+\, ,\qquad
	\alpha(\tau)=-\frac{i\mathcal{H}(\tau)}{2}\, .
	\label{eq:inflation-hermitian-hamiltonian}
	\end{align}

Let us now introduce non-Hermiticity into the graviton Hamiltonian by replacing the real frequency $k$ in the coefficient of $\hat K_0$ with a complex frequency defined by
	\begin{align}
	\omega(\tau)=k+i\omega_{\rm I}(\tau)\, ,
	\qquad \omega_{\rm I}(\tau)\in\mathbb R\, .
	\end{align}
Keeping the coefficients of $\hat K_\pm$ unchanged, we obtain the non-Hermitian Hamiltonian
	\begin{align}
	\hat H_k
	&=2\left[k+i\omega_{\rm I}(\tau)\right]\hat K_0
	-i\mathcal{H}\hat K_-
	+i\mathcal{H}\hat K_+\, .
	\label{eq:generator}
	\end{align}
    
\section{Tensor power spectrum}
\label{sec:result}
In this section, we calculate the tensor power spectrum
at the end of inflation. To this end, we use the time-dependent Dyson map to obtain the mode functions in the Hermitian representation.
\subsection{Initial conditions and evolution equations}
We assume that the imaginary part of the frequency
$\omega_{\rm I}(\tau)$ vanishes outside the interval
$[\tau_{\rm on},\tau_{\rm off}]\, ,$ with
$\tau_0<\tau_{\rm on}<\tau_{\rm off}<\tau_1\, .$
For convenience, we define the duration $L$ of this
interval and introduce the following dimensionless variables:
	\begin{align}
	\begin{gathered}
	L=\tau_{\rm off}-\tau_{\rm on}\, ,\qquad
	u=\frac{\tau-\tau_{\rm on}}{L}\, ,\qquad
	K=kL\, ,\qquad
	\rho=\frac{2\tau_1-\tau_{\rm on}}{L}\, ,\\[4pt]
	g(u)=L\omega_{\rm I}(\tau)\, ,\qquad
	A(u)=L\mathcal{H}(\tau)=\frac{1}{\rho-u}\, .
	\end{gathered}
	\label{eq:dimensionless}
	\end{align}
A dot denotes differentiation with respect to $u\, ,$
while a prime denotes differentiation with respect
to $\tau\, .$
The interval $[\tau_{\rm on},\tau_{\rm off}]$
corresponds to $0\leq u\leq1\, .$
We use $k$ and $K$ to label the modes when working
with the time variables $\tau$ and $u$, respectively.

We assume that the Dyson map and the metric operator
are both equal to the identity operator at the
initial time $\tau_0$:
	\begin{align}
	\hat\eta(\tau_0)&=\hat I\, ,\qquad
	\hat\Theta(\tau_0)=\hat I\, .
	\label{eq:initial-map}
	\end{align}
Thus, the two representations coincide at the initial time.
We take the initial state to be the Bunch--Davies (BD) vacuum. Let $f_k(\tau)$ and $\pi_k(\tau)$ be the mode functions
associated with the canonical variable and its conjugate
momentum, respectively.
For $\tau<\tau_{\rm on}\, ,$ they satisfy
	\begin{align}
	f_k''+\left(k^2-\frac{a''}{a}\right)f_k
	&=0\, ,\qquad
	\pi_k=f_k'-\mathcal{H}f_k\, .
	\label{eq:free-mode}
	\end{align}
The BD mode functions are given by
	\begin{align}
	f_k^{\rm BD}(\tau)&=\frac{1}{\sqrt{2k}}\left(1-\frac{i}{k(\tau-2\tau_1)}\right)e^{-i k(\tau-2\tau_1)}\, ,
	\qquad
	\pi_k^{\rm BD}(\tau)=-i\sqrt{\frac{k}{2}}e^{-i k(\tau-2\tau_1)}\, .
	\label{eq:BD}
	\end{align}
At $\tau_0\, ,$ we impose the initial conditions $f_k(\tau_0)=f_k^{\rm BD}(\tau_0)$ and $\pi_k(\tau_0)=\pi_k^{\rm BD}(\tau_0)\, .$ Since the Hamiltonian is Hermitian before $\tau_{\rm on}\, ,$ the metric operator remains equal to the identity. We choose the Dyson map to be the identity operator
throughout this interval. Therefore, we can start the numerical evolution at $\tau_{\rm on}$ with the analytically obtained BD mode functions $f_k^{\rm BD}(\tau_{\rm on})$ and $\pi_k^{\rm BD}(\tau_{\rm on})\, .$ In this way, we take into account the squeezing due to the de Sitter expansion prior to the non-Hermitian phase.

For each momentum pair $(\bm k,-\bm k)\, ,$ let $\hat U(u,0)$ be the evolution operator from the initial time $u=0$ to $u$ in the non-Hermitian representation, such that
$\ket{\Psi(u)}=\hat U(u,0)\ket{\Psi(0)}\, .$
Using $d\tau/du=L$ in the Schr\"odinger equation, we obtain the evolution equation for $\hat U(u,0)$:
	\begin{align}
	i\partial_u\hat U(u,0)
	&=L\hat H_k\hat U(u,0)\, .
	\end{align}
Applying the same similarity transformation $\hat a\mapsto\hat U^{-1}\hat a\hat U$ to the annihilation and creation operators preserves their canonical commutation relations even when $\hat U$ is non-unitary. Since the Hamiltonian is quadratic and couples only modes with opposite momenta, the operators $\hat a_{\bm k}$ and $\hat a_{-\bm k}^{\dagger}$ transform into linear combinations of themselves. Hence, we introduce the $2\times2$ matrix $U(u)$ defined by
	\begin{align}
	\hat U(u,0)^{-1}
	\begin{pmatrix}
	\hat a_{\bm k}\\
	\hat a_{-\bm k}^{\dagger}
	\end{pmatrix}
	\hat U(u,0)
	&=U(u)
	\begin{pmatrix}
	\hat a_{\bm k}\\
	\hat a_{-\bm k}^{\dagger}
	\end{pmatrix}\, .
	\label{eq:matrix-evolution-definition}
	\end{align}
Differentiating both sides of this equation with respect to $u$ and using the Schr\"odinger equation, we obtain
	\begin{align}
	\frac{dU}{du}
	\begin{pmatrix}
	\hat a_{\bm k}\\
	\hat a_{-\bm k}^{\dagger}
	\end{pmatrix}
	&=-iL\hat U^{-1}
	\begin{pmatrix}
	[\hat a_{\bm k},\hat H_k]\\
	[\hat a_{-\bm k}^{\dagger},\hat H_k]
	\end{pmatrix}
	\hat U\, .
	\end{align}
Using the canonical commutation relations, we find
	\begin{align}
	\begin{pmatrix}
	[\hat a_{\bm k},\hat H_k]\\
	[\hat a_{-\bm k}^{\dagger},\hat H_k]
	\end{pmatrix}
	&=H_k
	\begin{pmatrix}
	\hat a_{\bm k}\\
	\hat a_{-\bm k}^{\dagger}
	\end{pmatrix}\, ,
	\end{align}
where $H_k$ is the matrix representation of $\hat H_k$ obtained using Eq.~\eqref{eq:lie-matrices}. Hence, we obtain the evolution equation for $U(u)$:
	\begin{align}
	\frac{dU}{du}
	&=
	\begin{pmatrix}
	g(u)-iK & A(u)\\
	A(u) & -g(u)+iK
	\end{pmatrix}
	U(u)\, ,\qquad U(0)=\mathsf I\, .
	\label{eq:numerical-ODE}
	\end{align}
Hereafter, we denote the coefficient matrix by $D(u)=-iLH_k\, .$
The initial condition follows from $\hat U(0,0)=\hat I\, .$

\subsection{Mode evolution in the Hermitian representation}
Having obtained the evolution matrix $U(u)$ in the
non-Hermitian representation, let us now derive the
corresponding evolution matrix in the Hermitian
representation.
To this end, we first determine the metric operator
from the conservation of the physical norm and then
construct the Dyson map.
Using this map, we obtain the evolution matrix for
the canonical variable and its conjugate momentum.

Since the initial metric is the identity, conservation
of the physical norm implies
$U^\sharp\Theta U=\mathsf I\, ,$
where $\sharp$ is defined in Eq.~\eqref{eq:sharp}.
Hence, the matrix representation of the metric operator
is given by
	\begin{align}
	\Theta=(U^{-1})^\sharp U^{-1}\, .
	\end{align}
This is the matrix form of Eq.~\eqref{eq:general-metric-transport}. Since $\tr D=0$ and $U(0)=\mathsf I\, ,$ we have $\det U=1$ and hence $\det\Theta=1$ throughout the evolution.

To construct the Dyson map, we seek a matrix $\eta$ satisfying $\eta^\sharp=\eta$ and $\eta^2=\Theta\, .$ Since $\det\Theta=1\, ,$ the Cayley--Hamilton identity reads $\Theta^2-(\tr\Theta)\Theta+\mathsf I=0\, .$ Using this identity, we obtain
	\begin{align}
	\left(\Theta+\mathsf I\right)^2
	&=\left(\tr\Theta+2\right)\Theta\, .
	\label{eq:metric-square-identity}
	\end{align}
For convenience, we define
	\begin{align}
	\mathscr B\equiv\tr\Theta+2\, .
	\label{eq:boundary-definition}
	\end{align}
Note that $\mathscr B$ is real since $\Theta^\sharp=\Theta\, .$ For $\mathscr B>0\, ,$ it follows from Eq.~\eqref{eq:metric-square-identity} that
	\begin{align}
	\left(\frac{\Theta+\mathsf I}{\sqrt{\mathscr B}}\right)^2
	&=\Theta\, .
	\label{eq:metric-square-root}
	\end{align}
We thus choose the matrix representation of the Dyson map as
	\begin{align}
	\eta&=\frac{\Theta+\mathsf I}{\sqrt{\mathscr B}}\, .
	\label{eq:frame-definition}
	\end{align}
Taking the positive square root of $\mathscr B\, ,$ one can readily verify that $\eta^\sharp=\eta\, ,$ $\eta^2=\Theta\, ,$
and $\eta(0)=\mathsf I\, .$ This choice of the Dyson map is well defined as long as $\mathscr B>0$ throughout the evolution. At $\mathscr B=0\, ,$ the expression in Eq.~\eqref{eq:frame-definition} becomes ill-defined. For $\mathscr B<0\, ,$ a formal continuation of Eq.~\eqref{eq:frame-definition} gives
$\eta^\sharp\eta=-\Theta\, ,$ which does not satisfy the required relation $\eta^\sharp\eta=\Theta\, .$ Hence, in what follows, we restrict our analysis to frequency profiles for which $\mathscr B>0$ throughout the evolution.

Let $T(u)$ denote the evolution matrix in the Hermitian representation. Since the initial Dyson map is the identity, it follows from Eq.~\eqref{eq:general-dyson-state} that
	\begin{align}
	T&=\eta U\, .
	\label{eq:hermitian-transfer}
	\end{align}
The matrix $T$ satisfies $T^\sharp T=\mathsf I$ and $\det T=1\, ,$ as shown in Appendix~\ref{app:Dyson map}. Hence, it gives a canonical transformation in the oscillator basis.

Writing $U=(u_{ij})\, ,$ we define $X=u_{11}+u_{22}^*$ and $Y=u_{12}+u_{21}^*\, .$ Using $\Theta U=(U^{-1})^\sharp$ in
Eq.~\eqref{eq:hermitian-transfer}, we obtain
	\begin{align}
	T&=\frac{1}{\sqrt{\mathscr B}}
	\begin{pmatrix}
	X&Y\\
	Y^*&X^*
	\end{pmatrix}\, .
	\label{eq:canonical-transfer}
	\end{align}
The condition $\det T=1$ yields $\mathscr B=|X|^2-|Y|^2\, .$

Given the BD mode functions at $\tau_{\rm on}\, ,$ we can obtain the mode functions at $\tau_{\rm off}$ as follows:
	\begin{align}
	\begin{pmatrix}
	\sqrt{k}\,f_k(\tau_{\rm off})\\
	\pi_k(\tau_{\rm off})/\sqrt{k}
	\end{pmatrix}
	&=R(kL,1)
	\begin{pmatrix}
	\sqrt{k}\,f_k^{\rm BD}(\tau_{\rm on})\\
	\pi_k^{\rm BD}(\tau_{\rm on})/\sqrt{k}
	\end{pmatrix}\, .
	\label{eq:mode-evolution}
	\end{align}
Here, $R(K,u)$ denotes the real evolution matrix for
the rescaled mode functions $\sqrt{k}f_k$ and
$\pi_k/\sqrt{k}\, .$ The arguments $(kL,1)$ correspond to the dimensionless
wavenumber $K=kL$ and the final time $u=1$ of the non-Hermitian phase. It follows from Eq.~\eqref{eq:mode-oscillators} that
the oscillator variables correspond to the combinations $(\sqrt{k}\,f_k\pm i\pi_k/\sqrt{k})/\sqrt{2}\, .$ Hence, the two evolution matrices $R$ and $T$ are related by a change of basis as follows:
	\begin{align}
	R&=\frac12
	\begin{pmatrix}1&1\\-i&i\end{pmatrix}
	T
	\begin{pmatrix}1&i\\1&-i\end{pmatrix}\, .
	\label{eq:real-transfer-conversion}
	\end{align}
Substituting Eq.~\eqref{eq:canonical-transfer} into Eq.~\eqref{eq:real-transfer-conversion}, we obtain
	\begin{align}
	R&=\frac{1}{\sqrt{\mathscr B}}
	\begin{pmatrix}
	\operatorname{Re}(X+Y)&-\operatorname{Im}(X-Y)\\
	\operatorname{Im}(X+Y)&\operatorname{Re}(X-Y)
	\end{pmatrix}\, .
	\label{eq:real-transfer}
	\end{align}

After $\tau_{\rm off}\, ,$ the imaginary part of the frequency vanishes. Let $V(u,1)$ denote the evolution matrix in the oscillator basis generated by the standard Hermitian graviton
Hamiltonian after $\tau_{\rm off}\, .$ Since $U(u)=V(u,1)U(1)$ and
$V^\sharp=V^{-1}\, ,$ we obtain $\Theta(u)=V\Theta(1)V^{-1}\, .$
Note that $\tr\Theta$ and hence $\mathscr B$ remain constant after $\tau_{\rm off}\, .$ It follows from Eq.~\eqref{eq:frame-definition} that $\eta(u)=V\eta(1)V^{-1}$ and hence $T(u)=VT(1)\, .$ Thus, the mode functions obey Eq.~\eqref{eq:free-mode} until the end of inflation at $\tau_1\, ,$ with $f_k(\tau_{\rm off})$ and $\pi_k(\tau_{\rm off})$ obtained from Eq.~\eqref{eq:mode-evolution} as the initial conditions.

\subsection{Tensor power spectrum}
Let us now calculate the tensor power spectrum in the Hermitian representation defined by the Dyson map in Eq.~\eqref{eq:frame-definition}. In this representation, we assume that the relation
between the tensor perturbation and the canonical
variable is the same as in standard inflation:
	\begin{align}
	\hat h_{s,\bm k}(\tau)
	&=\frac{2\hat v_{s,\bm k}(\tau)}
	{a(\tau)M_{\rm Pl}}\, .
	\label{eq:observable}
	\end{align}
Note that the tensor two-point function is invariant under a further unitary change of representation, provided that both the state and the tensor operator are transformed consistently.

The dimensionless tensor power spectrum is defined by summing the power per logarithmic interval in wavenumber over the two polarizations~\cite{Baumann:2009ds}. Since the two polarizations have the same mode function, it follows from Eq.~\eqref{eq:observable} that
	\begin{align}
	\mathcal{P}_T(k,\tau_1)
	&=2\times\frac{k^3}{2\pi^2}
	\left|\frac{2f_k(\tau_1)}
	{a(\tau_1)M_{\rm Pl}}\right|^2
	=\frac{4k^3}{\pi^2a(\tau_1)^2M_{\rm Pl}^2}
	|f_k(\tau_1)|^2\, .
	\label{eq:power}
	\end{align}
In the absence of non-Hermiticity throughout inflation, the BD mode function in Eq.~\eqref{eq:BD} yields the standard tensor power spectrum:
	\begin{align}
	\mathcal{P}_T^{(0)}(k,\tau_1)
	&=\frac{2H_{\rm inf}^2}{\pi^2M_{\rm Pl}^2}
	\left[1+(k\tau_1)^2\right]\, .
	\label{eq:reference-power}
	\end{align}
For a given profile of $\omega_{\rm I}(\tau)\, ,$ we numerically solve Eq.~\eqref{eq:numerical-ODE} for each wavenumber $k\, .$
Using the transfer matrix in Eq.~\eqref{eq:real-transfer}, we obtain the mode functions at $\tau_{\rm off}$ from the BD mode functions at $\tau_{\rm on}\, .$ We then evolve the mode functions until the end of inflation according to the standard evolution equations given in Eq.~\eqref{eq:free-mode}. The details of this calculation are given in matrix form in Appendix~\ref{app:covariance}.

Note that the mode functions $f_k$ and $\pi_k$ at $\tau_{\rm off}$ contain a common factor of $1/\sqrt{\mathscr B(kL,1)}$ originating from the transfer matrix in Eq.~\eqref{eq:real-transfer}. Since the subsequent evolution equations are linear,
this factor remains in the mode function at the end of inflation.
Hence, it is useful to express the tensor power spectrum in the following form:
	\begin{align}
	\mathcal{P}_T(k,\tau_1)
	&=\mathcal{P}_T^{(0)}(k,\tau_1)
	\frac{\mathcal N(k,\tau_1)}{\mathscr B(kL,1)}\, .
	\label{eq:power-factorization}
	\end{align}
Here, $\mathcal N(k,\tau_1)$ denotes the power spectrum calculated without the common factor $1/\sqrt{\mathscr B(kL,1)}$ in the transfer matrix, normalized to the BD spectrum.
Therefore, if $\mathscr B(kL,1)$ has a sufficiently small positive minimum while $\mathcal N(k,\tau_1)$ remains finite and nonzero, a prominent peak can appear in the tensor power spectrum. In contrast to the enhancement due to a tachyonic instability induced by a primordial dark magnetic field~\cite{Kanno:2023fml}, the enhancement considered here is associated with a small denominator originating from the Dyson map.

\section{Conditions for prominent tensor peaks}
\label{sec:general-conditions}
In this section, we derive necessary conditions for the denominator $\mathscr B$ in Eq.~\eqref{eq:power-factorization} to vanish. Although the Dyson map becomes ill-defined at $\mathscr B=0\, ,$ these conditions are useful for identifying frequency profiles that yield small positive values of $\mathscr B\, .$ In particular, we obtain constraints on the integrals of the positive and negative parts of $\omega_{\rm I}$ in terms of the amount of expansion during the non-Hermitian phase.
\subsection{Necessary conditions for $\mathscr B=0$}
\label{sec:general-sign}
We assume that $g(u)=L\omega_{\rm I}(\tau)$ is real and integrable on $[0,1]$ and that $\rho>1\, .$ As in the previous section, we take the initial Dyson map to be the identity operator. We define the integrals of the positive and negative parts of $g(u)$ as follows:
	\begin{align}
	P&=\int_0^1\max[g(u),0]\,du\, ,
	\label{eq:general-areas}\\[4pt]
	N&=\int_0^1\max[-g(u),0]\,du\, .
	\label{eq:general-negative-area}
	\end{align}
Note that $P$ and $N$ can equivalently be expressed in terms of $\omega_{\rm I}(\tau)$ by integrating over conformal time. Since $A(u)=d\ln a(u)/du=1/(\rho-u)\, ,$ the number of e-folds from the beginning of the non-Hermitian phase to time $u$ is given by
	\begin{align}
	h(u)&\equiv\ln\frac{a(u)}{a(0)}
	=\int_0^u A(v)\,dv
	=\ln\frac{\rho}{\rho-u}\, .
	\label{eq:general-expansion}
	\end{align}
We denote the total number of e-folds during the non-Hermitian phase by $h_f=h(1)\, .$

To derive a lower bound on $\mathscr B\, ,$ let us introduce the evolution matrix $V(u,v;K)$ from time $v$ to time $u$ in the absence of non-Hermiticity, with $V(v,v;K)=\mathsf I\, .$ The off-diagonal element $[V(u,v;K)]_{12}$ characterizes the mixing between the annihilation and creation operators due to the expansion of the universe.
To quantify the effect of this mixing, we introduce the following quantity:
	\begin{align}
	C_0(K;u,v)&=1+2|[V(u,v;K)]_{12}|^2\, .
	\label{eq:input-free-weight}
	\end{align}
Since $\Theta=(UU^\sharp)^{-1}$ and $\det(UU^\sharp)=1\, ,$ we have
$\tr\Theta=\tr(UU^\sharp)\, .$ Hence, $\mathscr B=2+\tr(UU^\sharp)\, .$ Using this relation and the evolution equation $\dot U=DU\, ,$ we can derive the following integral equation for $\mathscr B$:
	\begin{align}
	\mathscr B(K,u)
	&=4+4\int_0^u dv\int_0^v dw\,
	g(v)g(w)C_0(K;v,w)
	[\mathscr B(K,w)-2]\, .
	\label{eq:input-denominator-integral}
	\end{align}
The quantity $C_0(K;u,v)$ is bounded from below by unity and from above by a function of the number of e-folds between $v$ and $u$:
	\begin{align}
	1\leq C_0(K;u,v)
	&\leq\cosh\!\left(2[h(u)-h(v)]\right)\, .
	\label{eq:input-free-weight-bound}
	\end{align}

Let us now investigate how small $\mathscr B$ can become at the end of the non-Hermitian phase, $u=1\, .$ In the absence of mixing, we have $C_0=1\, ,$ and Eq.~\eqref{eq:input-denominator-integral} gives $\mathscr B(K,1)=4\cosh^2(P-N)$ for any wavenumber $K\, .$ To understand the role of the mixing, let us consider
the first iteration of Eq.~\eqref{eq:input-denominator-integral}.
When $g(v)$ and $g(w)$ have opposite signs, their product is negative. The mixing enhances the magnitude of this negative
contribution through the factor $C_0(K;v,w)>1\, .$ In Appendix~\ref{app:general-area-bounds}, using Eq.~\eqref{eq:input-free-weight-bound}, we derive a lower bound on $\mathscr B$ by taking into account all orders of the iteration. The resulting lower bound, expressed in terms of $P$, $N$, and $h_f$, is given by
	\begin{align}
	\mathscr B(K,1)
	&\geq4+2[\cosh 2(P-N)-1]
	\no\\[4pt]
	&\quad-2[\cosh(2h_f)-1]\sinh(2P)\sinh(2N)\, .
	\label{eq:general-area-summed-bound}
	\end{align}
Using $1+\cosh(2x)=2\cosh^2x$ and $\cosh(2x)-1=2\sinh^2x\, ,$ we obtain
	\begin{align}
	\mathscr B(K,1)&\geq
	4\left[\cosh^2(P-N)
	-\sinh^2h_f\,\sinh(2P)\sinh(2N)\right]\, .
	\label{eq:general-area-lower-bound}
	\end{align}
Note that $\mathscr B\geq4$ if either $P$ or $N$ vanishes. Thus, $\omega_{\rm I}(\tau)$ must take both positive and negative values for $\mathscr B$ to approach zero.

For $\mathscr B(K,1)$ to vanish, the lower bound in Eq.~\eqref{eq:general-area-lower-bound} must be nonpositive. The expression in brackets can be factorized as
	\begin{align}
	&\cosh^2(P-N)-\sinh^2h_f\,\sinh(2P)\sinh(2N)
	\no\\[4pt]
	&=\cosh^2P\cosh^2N
	\left[1-e^{-2h_f}\tanh P\tanh N\right]
	\left[1-e^{2h_f}\tanh P\tanh N\right]\, .
	\label{eq:general-area-factorization}
	\end{align}
For finite $P$ and $N$, we have $0\leq\tanh P\tanh N<1\, .$ Hence, the first factor in square brackets is always positive. Since the factors $\cosh^2P$ and $\cosh^2N$ are also positive, the second factor in square brackets must be nonpositive for $\mathscr B$ to vanish. Thus, we obtain
	\begin{align}
	\tanh P\,\tanh N&\geq e^{-2h_f}\, .
	\label{eq:general-area-necessary}
	\end{align}
Since the right-hand side is positive, both $P$ and $N$ must be nonzero. Alternatively, Eq.~\eqref{eq:general-area-necessary} can be expressed as
	\begin{align}
	h_f\geq-\frac12\ln(\tanh P\tanh N)\, .
	\end{align}
Thus, for given values of $P$ and $N$, there is a minimum number of e-folds necessary for $\mathscr B$ to vanish. Increasing either $P$ or $N$ reduces the required number of e-folds. Whether this boundary can actually be reached depends on the time dependence of $\omega_{\rm I}$ and the wavenumber $K\, .$

In Sec.~\ref{sec:smooth}, we numerically investigate
whether a sign-changing profile of $\omega_{\rm I}$
can produce a prominent peak at finite wavenumber
without significantly modifying the standard tensor
power spectrum given in Eq.~\eqref{eq:reference-power}
on large scales.

\section{Numerical examples}
\label{sec:smooth}
Based on the analytical results obtained in the previous
section, we numerically calculate the tensor power
spectrum for several continuously differentiable
profiles of $\omega_{\rm I}(\tau)$ that change sign.
We choose the parameters so as to produce prominent
peaks and examine whether the tensor power spectrum
remains close to the standard result for
$\omega_{\rm I}=0$ on large scales.
In particular, we investigate the position, height,
and width of the peaks, as well as the squeezing
of the amplified graviton modes.
Finally, we compare the numerical results obtained
for three different envelope functions.
\subsection{Frequency profile and tensor spectrum}
\label{sec:numerical-reference}
As a first example, we consider a cosine profile for $\omega_{\rm I}(\tau)$ with a constant offset, modulated by an envelope function:
	\begin{align}
	\omega_{\rm I}(\tau)&=
	\begin{cases}
	\gamma w(u)\,[\cos(2\pi u+\psi)+c]\, ,
	&0<u<1\, ,\\[4pt]
	0\, ,&\text{otherwise}\, ,
	\end{cases}
	\qquad g(u)=L\omega_{\rm I}(\tau)\, .
	\label{eq:sinusoidal-profile}
	\end{align}
Here, $\gamma>0$ determines the overall amplitude, $\psi$ is the phase, $c$ is a constant offset, and $w(u)$ is the envelope function. As a reference envelope, we adopt
$w(u)=\sin^2(\pi u)\, .$ With this choice, both $\omega_{\rm I}$ and its first derivative vanish at $u=0$ and $u=1\, .$ Hence, the frequency profile is continuously differentiable at both endpoints.

Note that $\omega_{\rm I}(\tau)$ changes sign if and only if $|c|<1\, .$ Both $P$ and $N$ are proportional to $\gamma\, .$ Within the range $|c|<1$, increasing $c$ increases $P$ while decreasing $N$, with the other parameters fixed. To construct the reference profile, we fix the background parameters, the duration of the
non-Hermitian phase, and the phase $\psi$ as follows:
	\begin{align}
	L&=6\, ,\qquad \tau_{\rm off}=-2\, ,\qquad
	\tau_1=10^{-5}\, ,\qquad
	H_{\rm inf}=10^{-5}M_{\rm Pl}\, ,\qquad
	\psi=\frac{\pi}{6}\, .
	\label{eq:sinusoidal-settings}
	\end{align}
\begin{figure}[t]
 \centering
 \includegraphics[width=9cm]{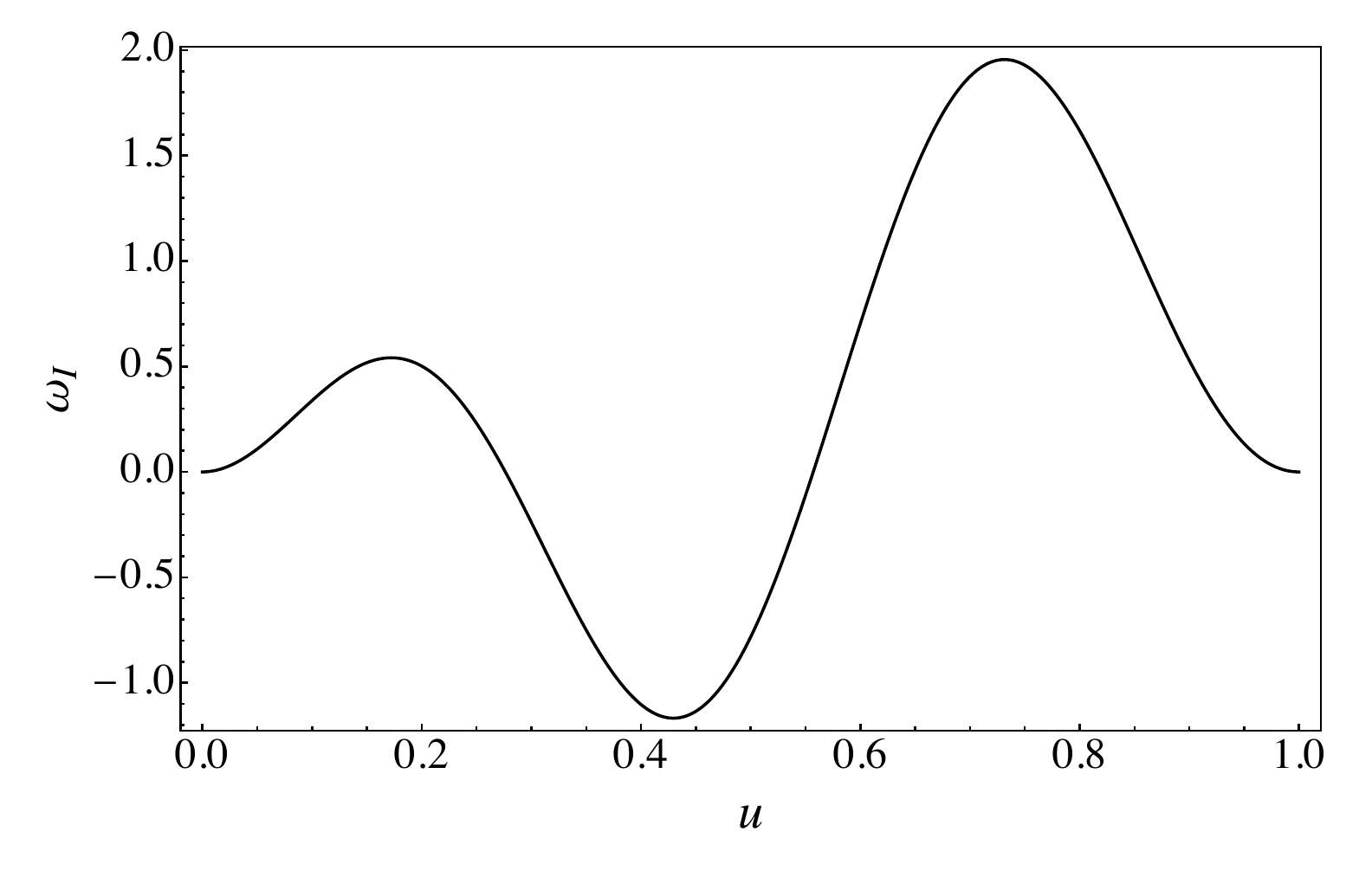}
 \caption{Reference profile of $\omega_{\rm I}$
in Eq.~\eqref{eq:sinusoidal-profile} with the
parameters given in Table~\ref{tab:reference-peak}.}
 \label{fig:general-profile}
\end{figure}
\begin{figure}[t]
 \centering
 \renewcommand{\thesubfigure}{(\alph{subfigure})}
 \captionsetup[subfigure]{labelformat=simple,hypcap=true,skip=3pt}
 \begin{subfigure}[b]{0.49\linewidth}
  \centering
  \includegraphics[width=\linewidth,trim=10bp 19bp 1bp 24bp,clip]
  {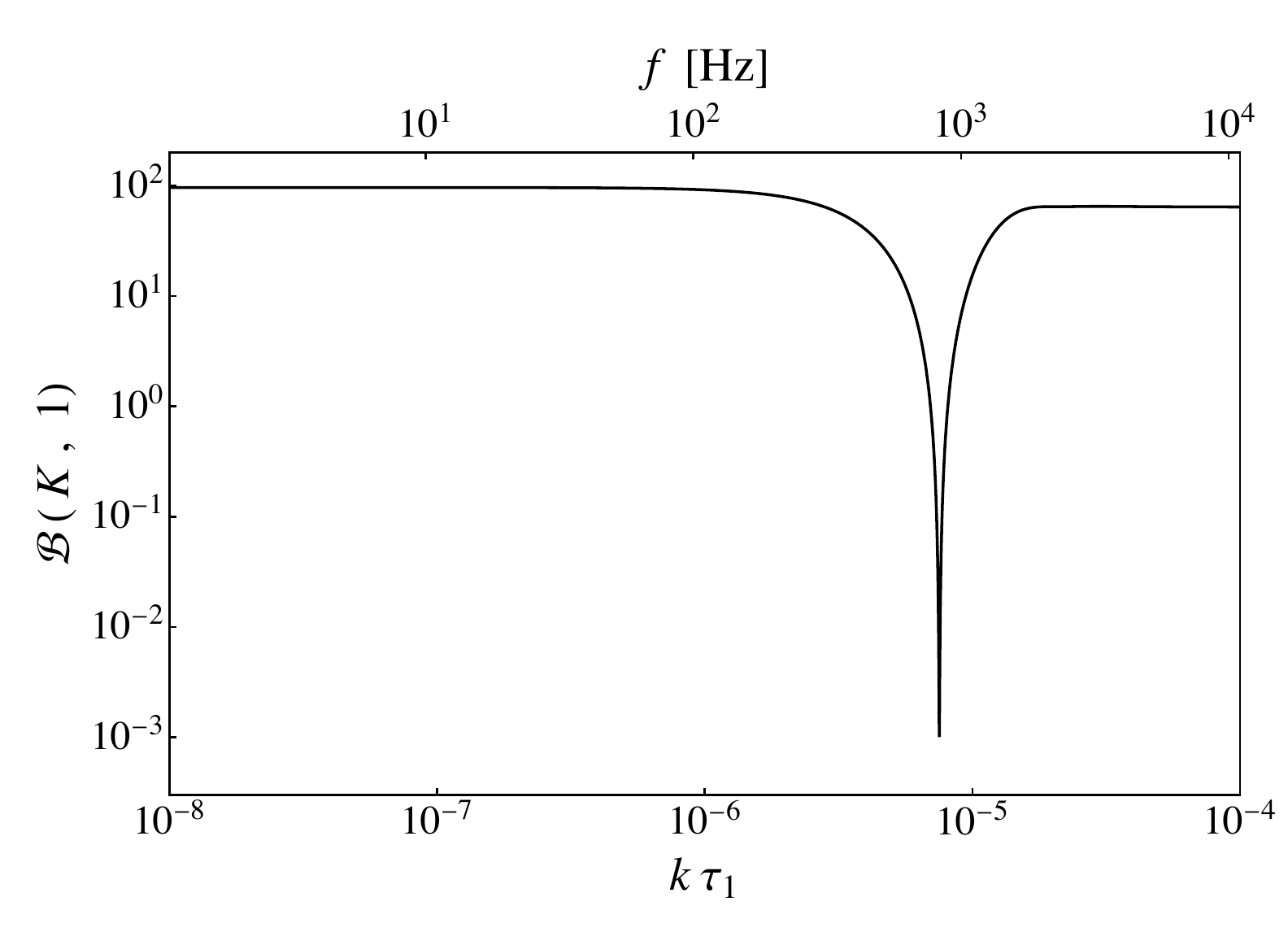}
  \caption{Denominator $\mathscr B(K,1)$}
  \label{fig:general-denominator}
 \end{subfigure}\hfill
 \begin{subfigure}[b]{0.49\linewidth}
  \centering
  \includegraphics[width=\linewidth,trim=10bp 19bp 1bp 24bp,clip]
  {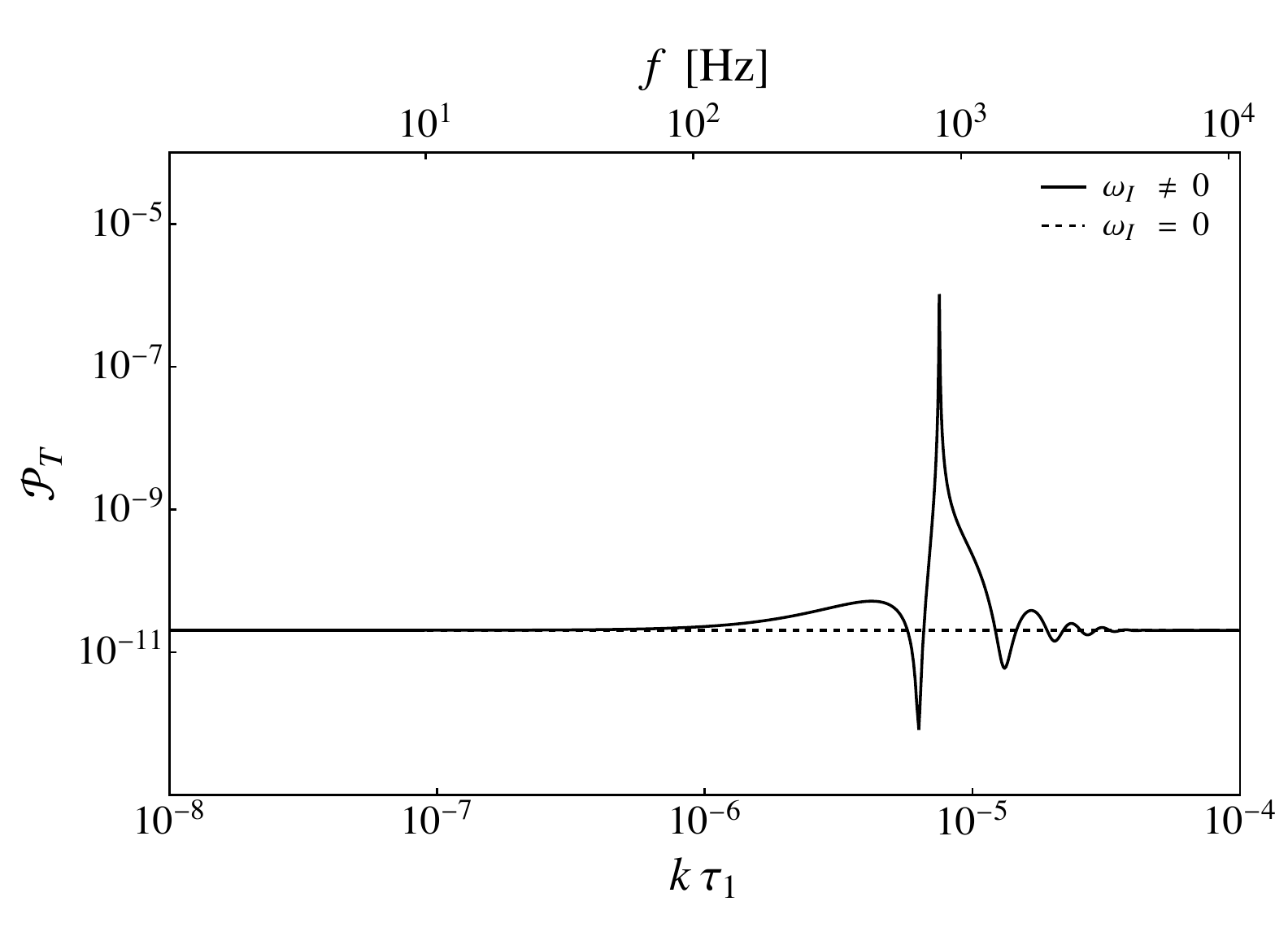}
  \caption{Tensor power spectrum $\mathcal P_T(k,\tau_1)$}
  \label{fig:general-spectrum}
 \end{subfigure}
 \caption{The denominator $\mathscr B(K,1)$ (a) and the tensor power spectrum $\mathcal P_T(k,\tau_1)$ (b) for the reference profile shown in Fig.~\ref{fig:general-profile}. Both quantities are plotted as functions of $k\tau_1$ on a common logarithmic scale. The minimum in (a) and the peak in (b) occur at approximately the same wavenumber, $k\tau_1\simeq7.53\times10^{-6}\, .$ The black dashed curve in (b) represents the standard tensor power spectrum for $\omega_{\rm I}=0\, .$ The upper horizontal axes indicate the corresponding present-day frequencies obtained using Eq.~\eqref{eq:frequency-conversion}.}
 \label{fig:general-reference}
\end{figure}

The non-Hermitian phase thus begins at $\tau_{\rm on}=-8\, ,$ and the scale factor grows by a factor of about four during this phase ($e^{h_f}\simeq 4$). As discussed in Sec.~\ref{sec:general-conditions}, a small positive value of the denominator in Eq.~\eqref{eq:power-factorization} can significantly enhance the tensor power spectrum if the numerator remains finite and nonzero. We choose the values of $\gamma$ and $c$ listed in
Table~\ref{tab:reference-peak} so that the minimum of the denominator, $b_*\equiv\min_K\mathscr B(K,1)\, ,$ is approximately $10^{-3}$ and the tensor power spectrum on large scales remains close to the standard prediction. The positive and negative areas of the resulting profile shown in Fig.~\ref{fig:general-profile} satisfy the necessary condition~\eqref{eq:general-area-necessary}.
\begin{table}[H]
 \centering
 \small
 \caption{Parameters of the reference profile and
the resulting tensor power peak.}
 \label{tab:reference-peak}
 \begin{tabular}{ccccc}
 \toprule
 $\gamma$ & $c$ & $K_{\rm peak}$ & $k_{\rm peak}\tau_1$ & $\mathcal P_{T,\rm peak}$ \\
 \midrule
 $3.39667$ & $0.635512$ & $4.51592$ & $7.5265\times10^{-6}$ & $1.0279\times10^{-6}$ \\
 \bottomrule
 \end{tabular}
\end{table}
Following the procedure described in Sec.~\ref{sec:result}, we calculate the tensor power spectrum for this profile. For each wavenumber $k$, we numerically solve Eq.~\eqref{eq:numerical-ODE} to obtain $U(1)$ and then construct the real transfer matrix $R$ using Eq.~\eqref{eq:real-transfer}. Using this matrix, we obtain the mode functions at $\tau_{\rm off}$ from the BD mode functions at $\tau_{\rm on}$ and subsequently evolve them until the end of inflation according to Eq.~\eqref{eq:free-mode}. The tensor power spectrum is then calculated using
Eq.~\eqref{eq:power}.

Interestingly, we find a prominent and narrow peak at finite wavenumber, while the tensor power spectrum on large scales remains close to the standard prediction. The numerator $\mathcal N$ in Eq.~\eqref{eq:power-factorization} remains finite
across the amplified band. The minimum of $\mathscr B$ shown in
Fig.~\ref{fig:general-denominator} and the peak in the tensor power spectrum shown in Fig.~\ref{fig:general-spectrum} occur at approximately the same wavenumber, $k\tau_1\simeq7.53\times10^{-6}\, .$ This result is consistent with the enhancement mechanism discussed in Sec.~\ref{sec:general-conditions}. As shown in Table~\ref{tab:reference-peak}, the peak amplitude of the tensor power spectrum is $\mathcal P_{T,\rm peak}=1.0279\times10^{-6}\, ,$ which is approximately $5.1\times10^4$ times larger than the standard prediction given by Eq.~\eqref{eq:reference-power} at the same wavenumber.

To estimate the present-day frequency of the peak, we assume instantaneous reheating followed by conservation of comoving entropy~\cite{Caprini:2018mtu}. The comoving wavenumber $k$ is related to the present-day frequency $f$ by
	\begin{align}
	f&=\frac{k}{2\pi a_0}
	=\frac{a_1}{a_0}\frac{H_{\rm inf}}{2\pi}
	(k\tau_1)\, ,
	\label{eq:frequency-conversion}
	\end{align}
where $a_1=a(\tau_1)=(H_{\rm inf}\tau_1)^{-1}$ and $a_0$ is the scale factor today. Conservation of comoving entropy yields
	\begin{align}
	\frac{a_1}{a_0}
	&=\left(\frac{g_{*s,0}}{g_{*s,\rm reh}}\right)^{1/3}
	\frac{T_0}{T_{\rm reh}}\, ,
	\end{align}
where $T_0$ and $T_{\rm reh}$ are the temperatures today and at reheating, respectively. Here, $g_{*s,0}$ and $g_{*s,\rm reh}$ denote the corresponding effective numbers of relativistic
degrees of freedom for the entropy density. Under the assumption of instantaneous reheating, the reheating temperature is determined by
	\begin{align}
	3M_{\rm Pl}^2H_{\rm inf}^2
	&=\frac{\pi^2}{30}g_{*,\rm reh}T_{\rm reh}^4\, ,
	\end{align}
where $g_{*,\rm reh}$ is the effective number of relativistic degrees of freedom for the energy density at reheating. Taking $g_{*,\rm reh}=g_{*s,\rm reh}=106.75\, ,$ we obtain the relation
	\begin{align}
	f=1.1032\times10^8(k\tau_1)\,\mathrm{Hz}\, .
	\end{align}
Hence, the peak at $k\tau_1\simeq7.53\times10^{-6}$ corresponds to a present-day frequency of approximately $830\,\mathrm{Hz}\, .$
\subsection{Peak position and duration}
\label{sec:numerical-duration}
For the reference envelope $w(u)=\sin^2(\pi u)\, ,$ we vary the duration of the non-Hermitian phase, $L=\tau_{\rm off}-\tau_{\rm on}\, ,$ while keeping the ending time fixed at $\tau_{\rm off}=-2\, .$ We consider $L=6,60,600,6000\, ,$ with $\tau_1=10^{-5}$ and $\psi=\pi/6\, .$ For each $L$, we choose $\gamma$ and $c$ so that $b_*$ remains close to its reference value and the tensor power spectrum on large scales remains close to the standard prediction. We also check that $\mathscr B(K,u)>0$ throughout the evolution for the wavenumbers considered.

Increasing $L$ shifts the onset of the non-Hermitian phase, $\tau_{\rm on}=\tau_{\rm off}-L\, ,$ to earlier times. Substituting $\rho=1+(2\tau_1-\tau_{\rm off})/L$ into Eq.~\eqref{eq:general-expansion} at $u=1$, we obtain the number of e-folds during the non-Hermitian phase:
	\begin{align}
	h_f&=\ln\!\left(1+
	\frac{L}{2\tau_1-\tau_{\rm off}}\right)\, .
	\label{eq:duration-efolds}
	\end{align}
Assuming that inflation lasts for 60 e-folds, the requirement that the non-Hermitian phase begin during inflation imposes an upper bound on $L$,
	\begin{align}
	L&\leq\tau_1e^{60}-(2\tau_1-\tau_{\rm off})
	\simeq1.14\times10^{21}\, ,
	\end{align}
in our reference units. 

\begin{figure}[t]
 \centering
 \renewcommand{\thesubfigure}{(\alph{subfigure})}
 \captionsetup[subfigure]{labelformat=simple,hypcap=true,skip=3pt}
 \begin{subfigure}[b]{0.49\linewidth}
  \centering
  \includegraphics[width=\linewidth,trim=10bp 13bp 2bp 24bp,clip]{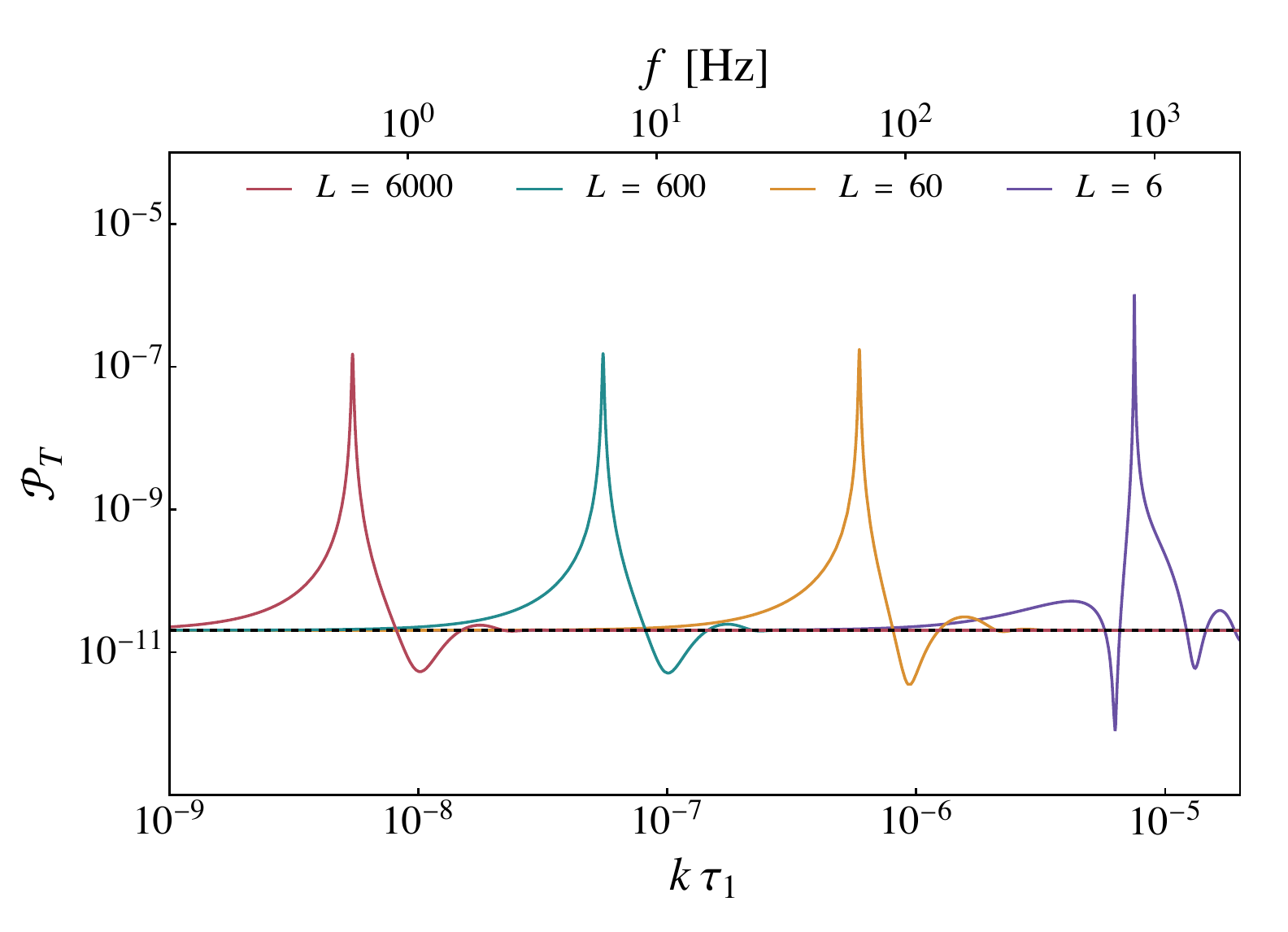}
  \caption{Varying the duration $L$}
  \label{fig:general-duration}
 \end{subfigure}\hfill
 \begin{subfigure}[b]{0.49\linewidth}
  \centering
  \includegraphics[width=\linewidth,trim=10bp 13bp 2bp 24bp,clip]{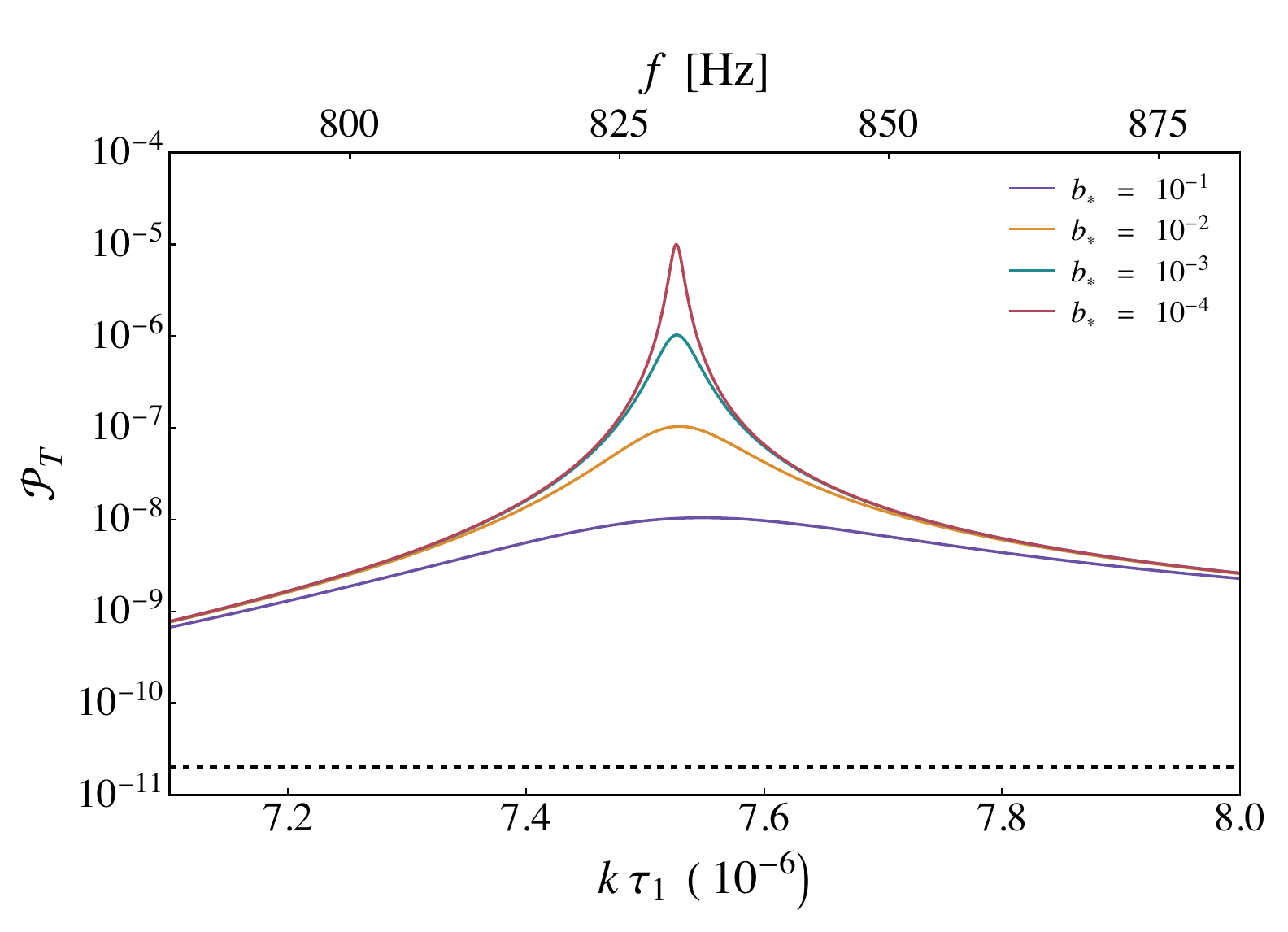}
  \caption{Varying the minimum $b_*$}
  \label{fig:general-peak-scan}
 \end{subfigure}
 \caption{Tensor power spectra for different values of the duration $L$ (a) and the minimum $b_*$ (b). In (a), the red, teal, ochre, and purple curves correspond to $L=6000,600,60,6\, ,$ respectively, with the parameter values given in Table~\ref{tab:general-duration}. In (b), the background parameters and phase are fixed as in Eq.~\eqref{eq:sinusoidal-settings}, and the parameter values are given in Table~\ref{tab:peak-depth-inputs}. Smaller values of $b_*$ yield higher and narrower peaks. In both panels, the black dashed curve represents the standard tensor power spectrum for $\omega_{\rm I}=0\, .$ The upper horizontal axes indicate the corresponding present-day frequencies obtained using Eq.~\eqref{eq:frequency-conversion}.}
 \label{fig:duration-and-depth}
\end{figure}

Using the relation $K=kL\, ,$ we can express the peak position in terms of $k_{\rm peak}\tau_1$ as
	\begin{align}
	k_{\rm peak}\tau_1
	&=\frac{\tau_1}{L}K_{\rm peak}\, .
	\label{eq:numerical-duration-scaling}
	\end{align}
As shown in Table~\ref{tab:general-duration}, $K_{\rm peak}$ decreases from $4.51592$ to $3.26596$ as $L$ increases by three orders of magnitude. Hence, the shift of the peak toward smaller
wavenumbers in Fig.~\ref{fig:general-duration} is mainly due to the factor $1/L$ in Eq.~\eqref{eq:numerical-duration-scaling}.
The scaling $k_{\rm peak}\propto L^{-1}$ is approximate because $\rho$ and the adjusted values of $\gamma$ and $c$ vary with $L\, .$ Extending the calculation to $L=6\times10^5$, we find that $\gamma=1.41808\times10^{-5}$ and $c=0.602170$ give $K_{\rm peak}\simeq3.26$ and $b_*\simeq10^{-3}\, .$ The corresponding present-day frequency is approximately $6.0\,\mathrm{mHz}\, .$
\begin{table}[htbp]
 \centering
 \small
\caption{Parameter values and the corresponding peak
positions and amplitudes of the tensor power spectra
for the reference envelope with $\tau_{\rm off}=-2\, ,$
$\tau_1=10^{-5}\, ,$ and $\psi=\pi/6\, .$}
 \label{tab:general-duration}
 \begin{tabular}{cccccc}
 \toprule
 $L$ & $\gamma$ & $c$ & $K_{\rm peak}$ & $k_{\rm peak}\tau_1$ & $\mathcal P_{T,\rm peak}$ \\
 \midrule
$6$ & $3.39667$ & $0.635512$ & $4.51592$ & $7.5265\times10^{-6}$ & $1.0279\times10^{-6}$ \\
$60$ & $0.172636$ & $0.608079$ & $3.54774$ & $5.9129\times10^{-7}$ & $1.7235\times10^{-7}$ \\
$600$ & $0.0146677$ & $0.603230$ & $3.31391$ & $5.5232\times10^{-8}$ & $1.5099\times10^{-7}$ \\
$6000$ & $0.00142485$ & $0.602327$ & $3.26596$ & $5.4433\times10^{-9}$ & $1.4878\times10^{-7}$ \\
 \bottomrule
 \end{tabular}
\end{table}
\subsection{Peak height and width}
\label{sec:numerical-height-width}
For the reference envelope, we vary $\gamma$ and $c$ while keeping the other parameters fixed at the values given in Eq.~\eqref{eq:sinusoidal-settings}. The resulting tensor power spectra are shown in Fig.~\ref{fig:general-peak-scan}, and the corresponding values of $\gamma$ and $c$ are listed in Table~\ref{tab:peak-depth-inputs}. As $b_*$ decreases from $10^{-1}$ to $10^{-4}\, ,$ the peak becomes higher and narrower.
For $b_*\simeq10^{-4}\, ,$ the peak amplitude is enhanced by a factor of $4.9\times10^5$ relative to the standard prediction at the same wavenumber. Remarkably, the tensor power spectrum on large scales differs from the standard prediction by less than
$0.02\%$ for all four profiles.

We define the enhancement factor at the peak by $\mathcal R_{\rm peak}=\mathcal P_T(k_{\rm peak},\tau_1)/\mathcal P_T^{(0)}(k_{\rm peak},\tau_1)\, .$ For the two smallest values of $b_*$, we find $b_*\mathcal R_{\rm peak}\simeq51\, ,$ while the full width at half maximum in $K$ is approximately $0.67\sqrt{b_*}\, .$

\begin{table}[htbp]
 \centering
 \small
\caption{Parameter values for the four curves in Fig.~\ref{fig:general-peak-scan}. The values of $b_*$ are given to one significant figure, and those of $\gamma$ and $c$ to six
significant figures.}
\label{tab:peak-depth-inputs}
 \begin{tabular}{lccc}
 \toprule
 Curve & $b_*$ & $\gamma$ & $c$ \\
 \midrule
 Purple & $10^{-1}$ & $3.39457$ & $0.635509$ \\
 Ochre  & $10^{-2}$ & $3.39674$ & $0.635521$ \\
 Teal   & $10^{-3}$ & $3.39667$ & $0.635512$ \\
 Red    & $10^{-4}$ & $3.39652$ & $0.635506$ \\
 \bottomrule
 \end{tabular}
\end{table}

To understand these numerical results, we expand the denominator $\mathscr B(K,1)$ around its minimum at $K=K_B$ as
	\begin{align}
	\mathscr B(K,1)
	&\simeq b_*+b_2(K-K_B)^2\, ,
	\label{eq:denominator-expansion}
	\end{align}
where $b_2=\tfrac12\partial_K^2\mathscr B(K_B,1)>0\, .$ For a sufficiently narrow peak, we approximate the numerator in Eq.~\eqref{eq:power-factorization} by its value at $K=K_B\, ,$
$\mathcal N_*=\mathcal N(K_B/L,\tau_1)\, .$ The peak then occurs at $K\simeq K_B$, and the enhancement factor is given by
	\begin{align}
	\mathcal R_{\rm peak}
	&\simeq\frac{\mathcal N_*}{b_*}\, .
	\label{eq:general-peak-height}
	\end{align}
Since the standard tensor power spectrum also varies negligibly across the peak, the full width at half maximum in $K$, denoted by $\Delta K_{\rm FWHM}$, is given by the separation between the two points at which $\mathscr B(K,1)\simeq2b_*\, .$ Hence, we obtain
	\begin{align}
	\Delta K_{\rm FWHM}
	&\simeq2\sqrt{\frac{b_*}{b_2}}\, .
	\label{eq:general-peak-width}
	\end{align}
    
For sufficiently small values of $b_*$, both $\mathcal N_*$ and $b_2$ vary only slightly. Equations~\eqref{eq:general-peak-height} and \eqref{eq:general-peak-width} thus explain the
scaling relations observed in our numerical results,
	\begin{align}
	\mathcal R_{\rm peak}\propto b_*^{-1}\, ,
	\qquad
	\Delta K_{\rm FWHM}\propto b_*^{1/2}\, .
	\end{align}
\subsection{Squeezing of the tensor modes}
\label{sec:numerical-squeezing}
To examine how the enhancement of the tensor power spectrum is reflected in the quantum state of gravitons, we calculate the squeezing parameter in the Hermitian representation~\cite{Kanno:2021vwu}. Using Eq.~\eqref{eq:mode-oscillators}, we express the Bogoliubov coefficients in terms of the mode functions $f_k$ and $\pi_k$ obtained in
Sec.~\ref{sec:result} as
	\begin{align}
	\alpha_k(\tau)&=\frac{1}{\sqrt{2}}
	\left(\sqrt{k}\,f_k+\frac{i\pi_k}{\sqrt{k}}\right)\, ,
	\qquad
	\beta_k(\tau)=\frac{1}{\sqrt{2}}
	\left(\sqrt{k}\,f_k-\frac{i\pi_k}{\sqrt{k}}\right)\, .
	\label{eq:squeezing-coefficients}
	\end{align}
These coefficients satisfy the normalization condition
$|\alpha_k|^2-|\beta_k|^2=1\, .$ The squeezing parameter is given by
	\begin{align}
	r_k(\tau)&=\operatorname{arsinh}|\beta_k(\tau)|\, .
	\label{eq:squeezing-parameter}
	\end{align}
For comparison, the BD mode functions in Eq.~\eqref{eq:BD} give the squeezing parameter in standard inflation $(\omega_{\rm I}=0)$ as
	\begin{align}
	r_k^{(0)}(\tau)&=\operatorname{arsinh}\!\left[
	\frac{1}{2k|\tau-2\tau_1|}\right]\, ,
	\qquad \tau\leq\tau_1\, .
	\label{eq:squeezing-standard}
	\end{align}
    
\begin{figure}[t]
 \centering
 \includegraphics[width=10cm]{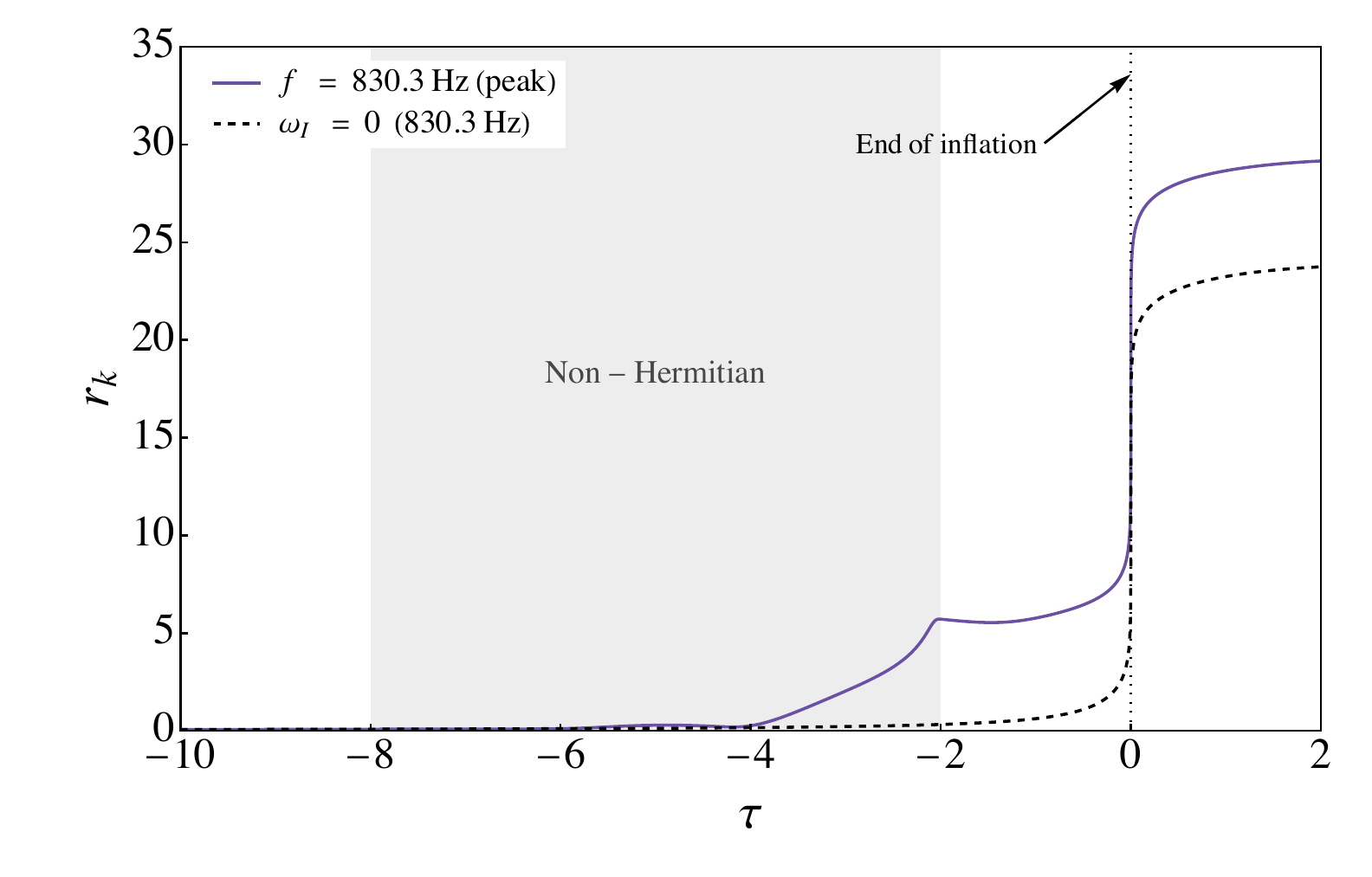}
\caption{Time evolution of the squeezing parameter for the peak mode of the reference spectrum. The purple solid curve corresponds to the peak mode with a present-day frequency of
$f\simeq830.3\,\mathrm{Hz}\, ,$ while the black dashed curve represents the standard result for $\omega_{\rm I}=0$ at the same frequency. The non-Hermitian phase corresponds to $-8<\tau<-2\, .$ The vertical dotted line indicates the end of inflation at $\tau_1=10^{-5}\, ,$ after which we assume radiation domination.}
 \label{fig:general-squeezing}
\end{figure}

Figure~\ref{fig:general-squeezing} shows the time evolution of the squeezing parameter for the peak mode of the reference spectrum, corresponding to a present-day frequency of $f\simeq830.3\,\mathrm{Hz}\, ,$ together with the standard result at the same frequency. During the non-Hermitian phase, we evolve the mode functions using the real transfer matrix in
Eq.~\eqref{eq:real-transfer}. After $\tau_{\rm off}\, ,$ the mode functions obey Eq.~\eqref{eq:free-mode} until the end of inflation.

To investigate the subsequent evolution of the squeezing parameter, we assume an instantaneous transition to radiation domination, during which the scale factor is given by
	\begin{align}
	a(\tau)&=\frac{\tau}{H_{\rm inf}\tau_1^2}\, ,
	\qquad \tau\geq\tau_1\, .
	\end{align}
Note that both $a$ and $a'$ are continuous at $\tau_1\, .$ Matching the mode functions $f_k$ and $\pi_k$ at $\tau_1\, ,$ we evolve them according to $f_k''+k^2f_k=0$ and $\pi_k=f_k'-f_k/\tau$ until $\tau=2\, .$

At the end of inflation, the squeezing parameter of the peak mode reaches $r_k\simeq17.21\, ,$ whereas the standard result at the same frequency is $r_k^{(0)}\simeq11.80\, .$ We see that the enhanced squeezing persists into the radiation-dominated era.
Note that, for a given wavenumber and time, the tensor power spectrum is proportional to $|\alpha_k+\beta_k|^2\, .$ Hence, the tensor power spectrum depends not only on the squeezing parameter but also on the relative phase of $\alpha_k$ and $\beta_k\, .$

Such enhanced squeezing may have interesting implications for probing the quantum nature of primordial gravitational waves~\cite{Kanno:2021gpt,Kanno:2025fpz}.
\subsection{Dependence on the envelope function}
\label{sec:numerical-shapes}
To examine whether the formation of a peak depends on the choice of envelope function, we consider two alternatives to the reference envelope $w_{\rm tri}(u)=\sin^2(\pi u)\, :$ a polynomial envelope and an exponential envelope given by
	\begin{align}
	w_{\rm poly}(u)&=16u^2(1-u)^2\, ,
	\label{eq:polynomial-envelope}\\[4pt]
	w_{\rm exp}(u)&=\exp\!\left[1-\frac{1}{4u(1-u)}\right]\, ,
	\label{eq:exponential-envelope}
	\end{align}
for $0<u<1\, .$ We extend each envelope by zero outside this interval. Since all three envelopes and their first derivatives
vanish at both endpoints, the resulting frequency profiles are continuously differentiable. In particular, the exponential envelope is infinitely differentiable, since all its derivatives vanish at both endpoints. Note that each envelope is normalized so that its maximum value is unity.

\begin{figure}[t]
 \centering
 \renewcommand{\thesubfigure}{(\alph{subfigure})}
 \captionsetup[subfigure]{labelformat=simple,hypcap=true,skip=3pt}
 \begin{subfigure}[b]{0.49\linewidth}
  \centering
  \includegraphics[width=\linewidth,trim=10bp 7bp 2bp 6bp,clip]{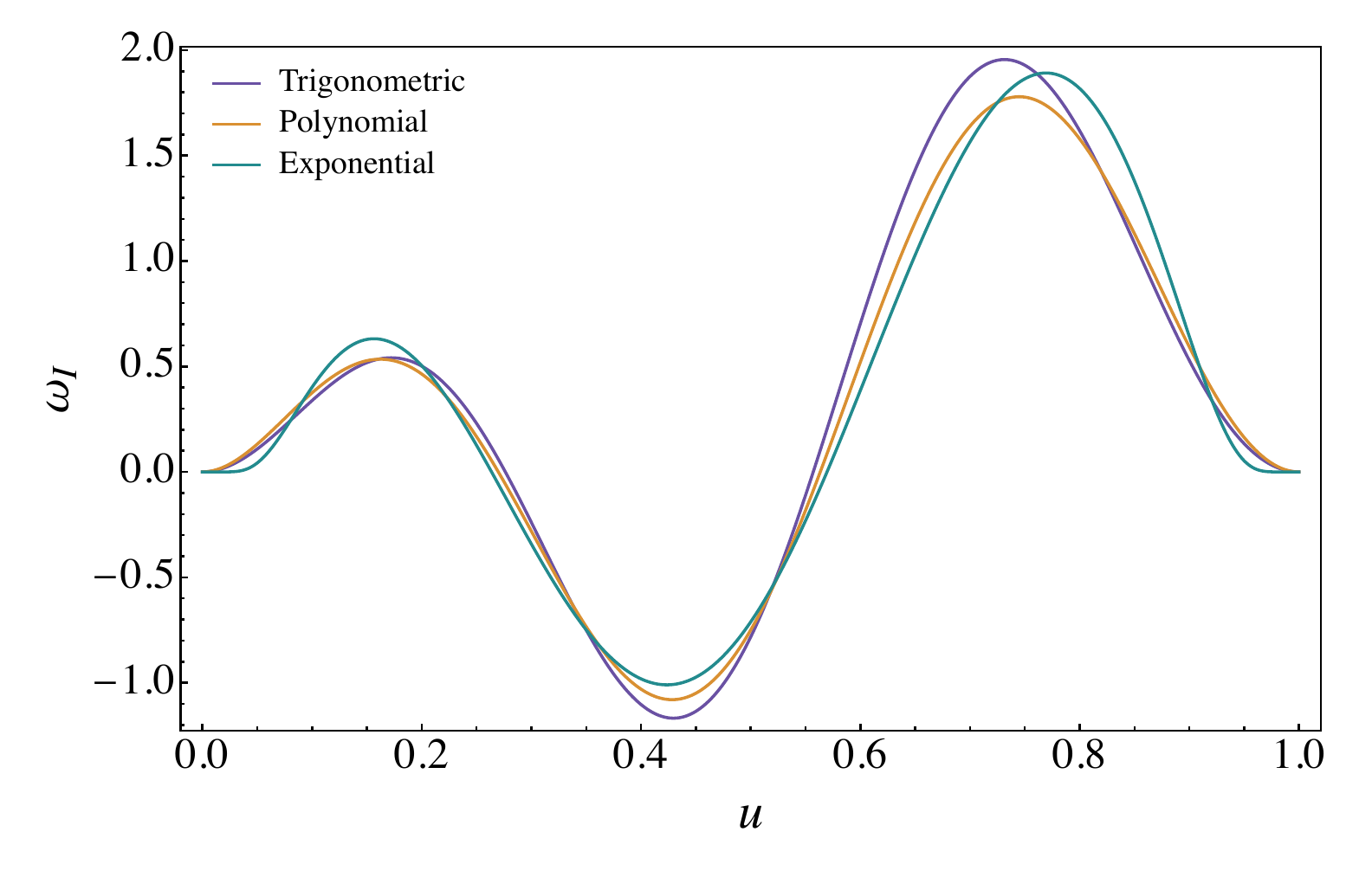}
  \caption{Imaginary part of the frequency $\omega_{\rm I}$}
  \label{fig:continuous-shapes}
 \end{subfigure}\hfill
 \begin{subfigure}[b]{0.49\linewidth}
  \centering
  \includegraphics[width=\linewidth,trim=10bp 14bp 2bp 24bp,clip]{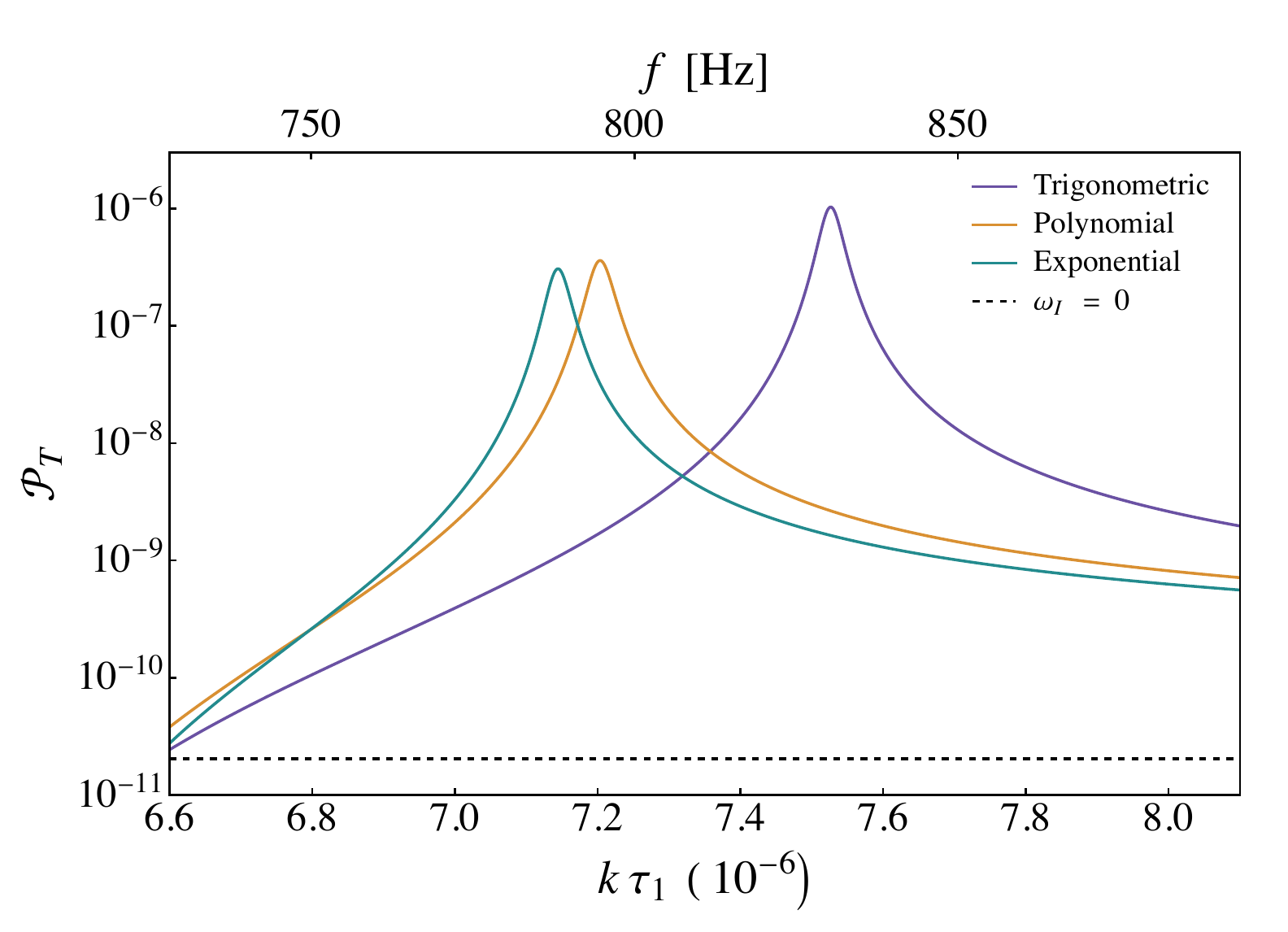}
 \caption{Tensor power spectra}
  \label{fig:continuous-shape-spectra}
 \end{subfigure}
\caption{Comparison of the results obtained for the trigonometric, polynomial, and exponential envelopes. Panel (a) shows the profiles of $\omega_{\rm I}$ in Eq.~\eqref{eq:sinusoidal-profile} with the parameter values listed in Table~\ref{tab:continuous-shapes}. Panel (b) shows the corresponding tensor power spectra. The black dashed curve represents the standard tensor power spectrum for $\omega_{\rm I}=0\, .$ The upper horizontal axis indicates the corresponding
present-day frequencies obtained using Eq.~\eqref{eq:frequency-conversion}.}
 \label{fig:envelope-comparison}
\end{figure}

For each envelope, we adjust $\gamma$ and $c$ while keeping the other parameters fixed at the values given in Eq.~\eqref{eq:sinusoidal-settings}. The resulting profiles of $\omega_{\rm I}$ are shown in Fig.~\ref{fig:continuous-shapes},
and the corresponding parameter values and peak amplitudes are listed in Table~\ref{tab:continuous-shapes}.
\begin{table}[htbp]
 \centering
 \small
 \setlength{\tabcolsep}{5pt}
\caption{Parameter values and the corresponding peak amplitudes of the tensor power spectra for the three envelope functions.
The remaining parameters are given in Eq.~\eqref{eq:sinusoidal-settings}.}
 \label{tab:continuous-shapes}
 \begin{tabular}{lccc}
 \toprule
 Envelope & $\gamma$ & $c$ & $\mathcal P_{T,\rm peak}$ \\
 \midrule
Trigonometric & $3.39667$ & $0.635512$ & $1.0279\times10^{-6}$ \\
Polynomial & $2.86189$ & $0.603958$ & $3.5962\times10^{-7}$ \\
Exponential & $2.42507$ & $0.572640$ & $3.0584\times10^{-7}$ \\
 \bottomrule
 \end{tabular}
\end{table}
As shown in Fig.~\ref{fig:continuous-shape-spectra},
all three tensor power spectra exhibit a prominent
and narrow peak at finite wavenumber while remaining
close to the standard prediction on large scales.
These results indicate that the enhancement mechanism
is not restricted to the particular choice of
envelope function considered in
Sec.~\ref{sec:numerical-reference}.
\section{Conclusions}
\label{sec:conclusion}
In this paper, we investigated whether non-Hermitian evolution of gravitons during inflation can produce a prominent peak in the primordial tensor power spectrum without significantly modifying the spectrum on large scales. We introduced a time-dependent imaginary part of the graviton frequency, $\omega_{\rm I}(\tau)$, common to all wavenumbers, during a finite period of inflation. Using a time-dependent Dyson map, we obtained an
equivalent Hermitian description of the system, in which we calculated the tensor power spectrum.

We found that the enhancement of the tensor power spectrum can be understood in terms of the factor $1/\mathscr B$ appearing in
Eq.~\eqref{eq:power-factorization}. A small positive minimum of $\mathscr B$ can lead to a prominent peak in the tensor power spectrum, provided that the numerator remains finite and
nonzero near the minimum. Interestingly, we showed that if $\omega_{\rm I}$ does not change sign, $\mathscr B$ is bounded from below by four for all wavenumbers. Furthermore, we derived the necessary condition for $\mathscr B$ to vanish,
	\begin{align}
	\tanh P\,\tanh N\geq e^{-2h_f}\, ,
	\end{align}
where $P$ and $N$ denote the integrated magnitudes of the positive and negative parts of $\omega_{\rm I}$, respectively, and $h_f$ is the number of e-folds during the non-Hermitian phase. In particular, both $P$ and $N$ must be nonzero. Thus, the imaginary part of the graviton frequency must change sign to produce a peak through the enhancement mechanism considered in this paper.

We then numerically calculated the tensor power spectra for three different envelope functions. For each envelope, we found parameter values for which a prominent and narrow peak appears on small scales while the tensor power spectrum on large scales remains close to the standard prediction. For the reference profile, the peak amplitude is enhanced by a factor of approximately $5\times10^4$ relative to the standard prediction
at the same wavenumber.

We also investigated the position, height, and width of the peak.
We found that increasing the duration $L$ of the non-Hermitian phase shifts the peak toward longer wavelengths, approximately according to $k_{\rm peak}\propto L^{-1}\, .$ Furthermore, near the minimum of the denominator, we obtained the approximate scaling relations $\mathcal R_{\rm peak}\propto b_*^{-1}$ and
$\Delta K_{\rm FWHM}\propto b_*^{1/2}\, .$ Thus, the peak becomes higher and narrower as $b_*$ decreases. We also found that the amplified graviton mode exhibits significantly enhanced squeezing, which persists into the radiation-dominated era in the
background considered here.

An interesting implication of our results is that the position of the peak can lie within the frequency bands of future gravitational wave detectors. For the reheating history assumed in Sec.~\ref{sec:numerical-reference}, the peak frequency is approximately $0.60\,\mathrm{Hz}$ for $L=6000$ and $6.0\,\mathrm{mHz}$ for $L=6\times10^5$, which lie in the frequency bands of DECIGO and LISA, respectively~\cite{Kawamura:2020pcg,LISA:2024hlh}. The detection of such a peak could therefore provide a clue to the underlying physics.

In this paper, we introduced the imaginary part of the graviton frequency phenomenologically. It would be interesting to investigate whether a sign-changing contribution to the graviton
frequency can arise from a microscopic theory of quantum gravity. Such a theory would allow us to determine whether a peak forms and, if so, to predict its position, height, and width. We are currently investigating this possibility~\cite{Kanno:WorkInProgress}.

\section*{Acknowledgments}
S.\ K. was supported by the Japan Society for the Promotion of Science (JSPS) KAKENHI Grant No. JP24K21548. J.\ S. was in part supported by JSPS KAKENHI Grants No. JP23K22491, No. JP24K21548, and No. JP25H02186. A.\ T. was supported by JSPS KAKENHI Grant Number JP25KJ1912.
\appendix
\section{Canonical evolution}
\label{app:Dyson map}
We verify that $T=\eta U$ preserves the canonical commutation relations and derive its component form. The Dyson map constructed in Eq.~\eqref{eq:frame-definition} satisfies $\eta^\sharp\eta=\Theta$ and $\det\eta=1\, .$ Hence
	\begin{align}
	T^\sharp T&=U^\sharp\eta^\sharp\eta U
	=U^\sharp\Theta U=\mathsf{I}\, .
	\end{align}
Thus $T$ preserves the canonical commutation relations. Using $\Theta U=(U^{-1})^\sharp$ in Eq.~\eqref{eq:hermitian-transfer}, we obtain
	\begin{align}
	T&=\frac{U+(U^{-1})^\sharp}{\sqrt{\mathscr{B}}}
	=\frac{1}{\sqrt{\mathscr{B}}}
	\begin{pmatrix}X&Y\\Y^*&X^*\end{pmatrix}\, .
	\end{align}
Here $X=u_{11}+u_{22}^*$ and $Y=u_{12}+u_{21}^*\, ,$ as in the main text. Taking the determinant of this expression and using $\det T=\det\eta\,\det U=1\, ,$ we obtain $\mathscr{B}=|X|^2-|Y|^2\, .$

\section{Tensor power spectrum from the transfer matrix}
\label{app:covariance}
We derive the expression used to calculate the tensor power spectrum at the end of inflation from the BD initial modes and the transfer matrix $R\, .$ For this purpose, we collect the real and imaginary parts of the BD modes into the matrix
	\begin{align}
	F_0(\tau,k)&=
	\begin{pmatrix}
	\cos s-\ds\frac{\sin s}{s}&\sin s+\ds\frac{\cos s}{s}\\[4pt]
	-\sin s&\cos s
	\end{pmatrix}\, ,\qquad s=k(\tau-2\tau_1)\, .
	\label{eq:F0}
	\end{align}
It obeys $\sqrt{k}\,f_k^{\rm BD}=(F_{0,11}-iF_{0,12})/\sqrt{2}$ and $\pi_k^{\rm BD}/\sqrt{k}=(F_{0,21}-iF_{0,22})/\sqrt{2}\, .$ When $\omega_{\rm I}=0\, ,$ the matrix $F_0(\tau_b,k)F_0(\tau_a,k)^{-1}$ propagates the scaled field and momentum modes from $\tau_a$ to $\tau_b\, .$ Their complete evolution to the end of inflation is therefore described by
	\begin{align}
	F_{\rm end}(k)&=
	F_0(\tau_1,k)F_0(\tau_{\rm off},k)^{-1}
	R(kL,1)F_0(\tau_{\rm on},k)\, .
	\label{eq:Fend}
	\end{align}
From right to left, these factors give the BD initial data at $\tau_{\rm on}\, ,$ the evolution through the non-Hermitian interval, and the subsequent free evolution to $\tau_1\, .$ In particular, $f_k(\tau_1)=(F_{{\rm end},11}-iF_{{\rm end},12})/\sqrt{2k}\, .$ Substituting into Eq.~\eqref{eq:power}, we obtain
	\begin{align}
	\mathcal{P}_T(k,\tau_1)&=
	\frac{2k^2(H_{\rm inf}\tau_1)^2}{\pi^2M_{\rm Pl}^2}
	\sum_{j=1}^2F_{{\rm end},1j}(k)^2\, .
	\label{eq:power-matrix}
	\end{align}
\section{Lower bound on $\mathscr B$}
\label{app:general-area-bounds}
We derive the lower bound~\eqref{eq:general-area-summed-bound} by separating the positive and negative contributions to the time-ordered expansion of $\mathscr B\, .$

Write $D=D_0+gJ\, ,$ where $J=\operatorname{diag}(1,-1)$ and
	\begin{align}
	D_0(u)&=\begin{pmatrix}-iK&A(u)\\A(u)&iK\end{pmatrix}\, .
	\end{align}
The propagator $V(u,v;K)$ for $g=0$ satisfies $V^\sharp=V^{-1}$ and has the form
	\begin{align}
	V=\begin{pmatrix}a&b\\b^*&a^*\end{pmatrix}\, .
	\label{eq:free-propagator-form}
	\end{align}
Its entries obey $|a|^2-|b|^2=1\, ,$ so the mixing weight in Eq.~\eqref{eq:input-free-weight} can be written as
	\begin{align}
	C_0(K;u,v)=\tfrac12\tr[J V J V^{-1}]=1+2|b|^2\, .
	\label{eq:general-C-trace}
	\end{align}
Set $Q=UU^\sharp\, ,$ $x=\tfrac12\tr Q\, ,$ and $y=\tfrac12\tr(JQ)\, .$ Since $\det Q=1\, ,$ $\tr Q^{-1}=\tr Q$ and $\mathscr B=2+2x\, .$ Using $D^\sharp=-D_0+gJ\, ,$ we obtain the evolution equation for $Q\, ,$
	\begin{align}
	\dot Q=DQ+QD^\sharp=[D_0,Q]+g\{J,Q\}\, .
	\label{eq:Q-evolution}
	\end{align}
The anticommutator in the source term is diagonal and depends only on the two traces $x$ and $y\, ,$
	\begin{align}
	\{J,Q\}=2y\mathsf I+2xJ\, .
	\label{eq:Q-anticommutator}
	\end{align}
Integrating Eq.~\eqref{eq:Q-evolution} with the free propagator $V$ and $Q(K,0)=\mathsf I$ gives
	\begin{align}
	Q(K,u)&=\mathsf I+2\int_0^u g(v)\left[y(K,v)\mathsf I+x(K,v)V(u,v;K)J V(u,v;K)^{-1}\right]dv\, .
	\label{eq:general-Q-integral}
	\end{align}
Taking the trace and the trace after multiplication by $J\, ,$ and using $\tr J=0$ and Eq.~\eqref{eq:general-C-trace}, gives
	\begin{align}
	x(K,u)&=1+2\int_0^u g(v)y(K,v)\,dv\, ,
	\label{eq:Q-trace-x}\\[4pt]
	y(K,u)&=2\int_0^u g(v)C_0(K;u,v)x(K,v)\,dv\, .
	\label{eq:Q-trace-y}
	\end{align}
Substituting Eq.~\eqref{eq:Q-trace-y} into Eq.~\eqref{eq:Q-trace-x} yields
	\begin{align}
	x(K,u)&=1+4\int_0^u dv\int_0^v dw\,
	g(v)g(w)C_0(K;v,w)x(K,w)\, .
	\label{eq:general-Volterra}
	\end{align}
Since $\mathscr B=2+2x\, ,$ this is Eq.~\eqref{eq:input-denominator-integral}.

Each substitution adds two earlier times and a factor $4g(u_{2r})g(u_{2r-1})C_0(K;u_{2r},u_{2r-1})\, .$ Define the contribution with $2m$ factors of $g$ by
	\begin{align}
	\mathcal A_m(K,u)
	&=\int_{0<u_1<\cdots<u_{2m}<u}\!
	\prod_{j=1}^{2m}g(u_j)
	\prod_{r=1}^{m}C_0(K;u_{2r},u_{2r-1})\,d\bm u\, .
	\label{eq:general-amplification-integrals}
	\end{align}
Here $d\bm u=du_1\cdots du_{2m}\, .$ Repeating the substitution gives
	\begin{align}
	\mathscr B(K,u)&=4+2\sum_{m=1}^{\infty}4^m\mathcal A_m(K,u)\, .
	\label{eq:general-B-series}
	\end{align}

To bound the weights and justify the infinite sum, write $\Delta h=h(u)-h(v)\, .$ The largest eigenvalue of the Hermitian part of $D_0$ is $A\, ,$ which gives $\|V(u,v;K)\|_2\leq e^{\Delta h}\, .$ The singular values of $V$ are reciprocal, so
	\begin{align}
	1\leq C_0(K;u,v)&=\tfrac12\tr(V^\dagger V)\leq\cosh(2\Delta h)\, .
	\end{align}
In each ordered integral, the intervals $[u_{2r-1},u_{2r}]$ are disjoint and lie within $[0,u]\, .$ Since $h$ is increasing, their total expansion satisfies
	\begin{align}
	\sum_{r=1}^m[h(u_{2r})-h(u_{2r-1})]&\leq h(u)\, .
	\end{align}
For $a,b\geq0\, ,$ $\cosh(a+b)=\cosh a\cosh b+\sinh a\sinh b\geq\cosh a\cosh b\, .$ Applying this identity repeatedly gives
	\begin{align}
	1\leq\prod_{r=1}^m C_0(K;u_{2r},u_{2r-1})
	&\leq\prod_{r=1}^m\cosh\!\left(2[h(u_{2r})-h(u_{2r-1})]\right)\no\\[4pt]
	&\leq\cosh\!\left(2\sum_{r=1}^m[h(u_{2r})-h(u_{2r-1})]\right)\no\\[4pt]
	&\leq\cosh[2h(u)]\, .
	\label{eq:general-paired-kernel-bound}
	\end{align}
With $G(u)=\int_0^u|g(v)|\,dv\, ,$ permutation symmetry gives
	\begin{align}
	|\mathcal A_m(K,u)|
	&\leq\cosh[2h(u)]\int_{0<u_1<\cdots<u_{2m}<u}\prod_{j=1}^{2m}|g(u_j)|\,d\bm u\no\\[4pt]
	&=\cosh[2h(u)]\frac{G(u)^{2m}}{(2m)!}\, .
	\label{eq:general-series-convergence}
	\end{align}
The series converges absolutely and uniformly in $K$ and $0\leq u\leq1\, .$ For fixed $K\, ,$ the function $x(K,\cdot)$ is bounded, and the absolute remainder after $M$ substitutions is at most
	\begin{align}
	\sup_{0\leq v\leq u}|x(K,v)|\,
	\cosh[2h(u)]\frac{[2G(u)]^{2M+2}}{(2M+2)!}
	&\longrightarrow0\qquad(M\to\infty)\, .
	\end{align}

At $u=1\, ,$ define the unweighted positive and negative contributions by
	\begin{align}
	J_m^\pm
	&=\frac12\int_{0<u_1<\cdots<u_{2m}<1}
	\left[\prod_{j=1}^{2m}|g(u_j)|\pm\prod_{j=1}^{2m}g(u_j)\right]d\bm u\, .
	\label{eq:general-signed-masses-definition}
	\end{align}
The integrands are symmetric under permutations of the $2m$ times, so each ordered integral is $1/(2m)!$ of the integral over the unit cube. Using $\int_0^1 g\,du=P-N$ and $\int_0^1|g|\,du=P+N\, ,$ we obtain
	\begin{align}
	J_m^\pm&=\frac{(P+N)^{2m}\pm(P-N)^{2m}}{2(2m)!}\, .
	\label{eq:general-signed-integral-masses}
	\end{align}
Equation~\eqref{eq:general-paired-kernel-bound} bounds the weight from below by $1$ on positive products and from above by $\cosh(2h_f)$ on negative products. Hence
	\begin{align}
	\mathcal A_m(K,1)&\geq J_m^+-\cosh(2h_f)J_m^-\no\\[4pt]
	&=(J_m^+-J_m^-)-[\cosh(2h_f)-1]J_m^-\, .
	\label{eq:general-signed-term-bound}
	\end{align}
Summing Eq.~\eqref{eq:general-signed-integral-masses} over $m\geq1$ gives
	\begin{align}
	\sum_{m=1}^{\infty}4^m(J_m^+-J_m^-)
	&=\cosh[2(P-N)]-1\, ,\label{eq:general-signed-mass-sum}\\[4pt]
	\sum_{m=1}^{\infty}4^mJ_m^-
	&=\sinh(2P)\sinh(2N)\, .\label{eq:general-negative-mass-sum}
	\end{align}
Using these two sums in Eqs.~\eqref{eq:general-B-series} and~\eqref{eq:general-signed-term-bound}, we recover Eq.~\eqref{eq:general-area-summed-bound} in the form
	\begin{align}
	\mathscr B(K,1)
	&\geq4+2[\cosh 2(P-N)-1]-2[\cosh(2h_f)-1]\sinh(2P)\sinh(2N)\, .
	\label{eq:general-area-summed-bound-appendix}
	\end{align}

\printbibliography
\end{document}